\documentclass[11pt,a4paper]{article}
\usepackage[margin=1in]{geometry}
\usepackage{amsmath,amssymb,amsthm,mathtools}
\usepackage{graphicx}
\usepackage{tikz-cd}
\usetikzlibrary{arrows.meta}
\usepackage{xcolor}
\usepackage{booktabs}
\usepackage{enumitem}
\usepackage[colorlinks=true,linkcolor=blue!50!black,citecolor=blue!50!black,urlcolor=blue!50!black]{hyperref}
\hypersetup{pdfauthor={K. L. Ramya and Shiroman Prakash}}
\graphicspath{{figures/}}
\newtheorem{theorem}{Theorem}[section]
\newtheorem{proposition}[theorem]{Proposition}
\newtheorem{lemma}[theorem]{Lemma}
\newtheorem{corollary}[theorem]{Corollary}
\theoremstyle{definition}
\newtheorem{definition}[theorem]{Definition}
\theoremstyle{remark}
\newtheorem{remark}[theorem]{Remark}

\newcommand{\Z}{\mathbb{Z}}
\newcommand{\R}{\mathbb{R}}
\newcommand{\C}{\mathbb{C}}
\newcommand{\Zd}{\Z_d}
\newcommand{\Tr}{\operatorname{Tr}}
\newcommand{\Iso}{\operatorname{Iso}}
\newcommand{\Sub}{\operatorname{Sub}}
\newcommand{\Hom}{\operatorname{Hom}}
\newcommand{\ket}[1]{|#1\rangle}
\newcommand{\proj}[1]{|#1\rangle\langle #1|}
\newcommand{\sym}[2]{[#1,#2]}
\newcommand{\perpc}{^{\perp}}
\newcommand{\res}[2]{#1|_{#2}}
\newcommand{\norm}[1]{\lVert #1\rVert}
\newcommand{\Dist}{\Delta}
\newcommand{\Sgn}{\Delta^{\!\pm}}

\title{Wigner Negativity and the Shape of a Quantum State}
\author{K.~L.~Ramya \quad and \quad Shiroman Prakash\\[4pt]
\small Department of Physics and Computer Science, Dayalbagh Educational Institute,\\
\small Dayalbagh, Agra 282005, India}
\date{}

\begin{document}
\maketitle

\begin{abstract}
A classical state is a probability distribution on phase space. A quantum state also has a distribution on phase space, its Wigner function, but some of the probabilities can be negative. Here, we replace phase space by a new space that depends on the state, so that all probabilities are non-negative. We construct this space for every state of $n$ qudits of odd prime dimension $d$. If the Wigner function is non-negative, then the space is phase space itself, a discrete torus. Otherwise no single probability distribution on the torus reproduces the statistics of all Pauli measurements, and the space consists of several copies of the torus joined together. We start from a Grothendieck topology, which is a rule that says when a family of pieces covers an object. Here the sets of commuting measurements cover phase space, and the Wigner function is the unique way to combine the statistics of these sets into one distribution on phase space, if we allow negative probabilities. We show that one qutrit has exactly six spaces up to Clifford unitaries, among them a hollow tetrahedron for the strange state. For one qudit we also construct a surface, which for a Wigner-negative state is a torus with at most $2d-2$ crosscaps. Finally, we prove that no single run of a stabilizer protocol turns one qudit into two qudits that are both Wigner negative.
\end{abstract}

% =====================================================================
\section{Introduction}\label{sec:intro}

What distinguishes a quantum state from a classical state? One answer is \emph{contextuality}. The statistics of measurements are contextual if we cannot explain them by a probability distribution on outcomes that are fixed in advance and do not depend on which other measurements we perform at the same time. Another answer is \emph{Wigner negativity}. The Wigner function represents a quantum state by a function on phase space, and this function can take negative values. For Pauli measurements on two or more qudits, that is, quantum systems of a fixed odd prime dimension, the two answers agree, since the statistics are contextual exactly when the Wigner function is negative somewhere~\cite{Howard,Delfosse}. Wigner negativity is also necessary for a quantum advantage in a standard model of quantum computation~\cite{BK}. If the inputs are prepared independently in states with non-negative Wigner functions, then a classical computer can simulate the computation efficiently~\cite{VFGE}. One of us recently proved a converse~\cite{Dec}. If we may also use any states of two qudits with non-negative Wigner functions, then copies of any Wigner-negative state suffice for universal quantum computation. Several quantities measure how negative a Wigner function is. In this paper, we ask a different question. What does negativity look like?

In classical mechanics, the state of a particle is a point in phase space, and our uncertainty about the state is a probability distribution on phase space. In 1932 Wigner~\cite{Wigner} introduced a quantum counterpart of this distribution. Moyal~\cite{Moyal} later described the Wigner function as the Fourier transform of the expectation values of the operators $e^{i(aQ+bP)}$, where $Q$ is the position and $P$ the momentum. The integrals of the Wigner function over the parallel lines $aq+bp=c$ give the probability distribution of the observable $aQ+bP$, and the Wigner function is the only function on phase space with this property for all $a$ and $b$~\cite{BG}. However, the Wigner function can take negative values. For this reason Wigner did not interpret the function as a true probability, and used it as an auxiliary tool for calculations. Among pure states negative values are the rule, since the only pure states of a particle on a line with a non-negative Wigner function are the Gaussian states~\cite{Hudson}.

Feynman~\cite{FeynmanSim} asked whether a probabilistic classical computer can simulate quantum physics, and observed that the only difference between a probabilistic classical world and the equations of the quantum world appears to be that some probabilities would have to be negative. His example was a single two-state system, described by one weight for each pair of outcomes of two incompatible spin measurements. One of the four weights can be negative, but the outcomes of a measurement correspond to sums of two weights, and these sums are valid probabilities. Feynman later argued that negative probabilities are acceptable in the intermediate steps of a calculation, as long as every event that we can verify has a non-negative probability~\cite{FeynmanNeg}. A real function that has total $1$ but can take negative values, such as the Wigner function, is called a \emph{quasiprobability distribution}.

The goal of this paper is a better understanding of Wigner functions, their negativity and quasiprobabilities. Negative probabilities keep the phase space of classical mechanics and change the rules of probability. Here, we keep the rules of probability and change phase space.

We work with finite systems, for which phase space is finite. A \emph{qudit} has basis states $\ket x$ labelled by the integers $x$ modulo $d$, where $d$ is an odd prime, and a \emph{qutrit} is a qudit with $d=3$. Position and momentum are now integers modulo $d$, so the phase space of $n$ qudits is the finite lattice $\Zd^{2n}$ with periodic boundary conditions, a discrete torus. For one qutrit it is a $3\times3$ grid of nine points. The shift $X\ket x=\ket{x+1}$ and the phase $Z\ket x=e^{2\pi ix/d}\ket x$ replace the translations in position and in momentum. The products of these operators on the $n$ qudits, with suitable phases, are the \emph{Pauli operators}. There is one Pauli operator for each vector of the lattice. The eigenvalues of a Pauli operator are powers of $e^{2\pi i/d}$, and the outcome of a Pauli measurement is the exponent, an integer modulo $d$. For example, a measurement of $Z$ on the state $\ket x$ gives the outcome $x$.

The Wigner function $W_\rho$ of a state $\rho$ is again the Fourier transform of the expectation values of these operators~\cite{Wootters,Gross}. It assigns a real number to each lattice point, with total sum $1$. For one qudit, its sums along parallel lines are probabilities, as in the continuous case. Each Pauli operator other than the identity divides the $d^2$ lattice points into $d$ parallel lines, one for each outcome, and the sum of $W_\rho$ along a line is the probability of that outcome. The pure states with $W_\rho\ge0$ are the \emph{stabilizer states}, the finite counterparts of the Gaussian states~\cite{Gross}. If some value of $W_\rho$ is negative, then we call the state \emph{Wigner negative}.

Negative probabilities also appear in the approach to contextuality of Abramsky and Brandenburger~\cite{AB}. Their primary structure is a set of measurements, together with the \emph{contexts}, which are the sets of measurements that we can perform at the same time. The statistics of two contexts agree on the measurements that the contexts share. In spite of this agreement, there may be no probability distribution on the joint outcomes of all measurements that reproduces the statistics of every context, and then the statistics are contextual. If we allow negative weights, then such a joint distribution always exists~\cite[Theorem~5.9]{AB}.

What does this approach say about a single qudit? A maximal context of a single qudit consists of the powers of one Pauli operator, and two different maximal contexts share only the identity. So we can choose the outcomes of different contexts independently, and the product of their distributions explains the statistics. Hence the Pauli measurements on a single qudit never show contextuality, although the Wigner function of the qudit can be negative. Howard et al.~\cite{Howard} therefore add a second qudit, and joint Pauli measurements on both qudits then detect the negativity of the first qudit. We look for a description of the single qudit itself.

To include the single qudit, we take the structure of phase space as primary, in place of contextuality. On the classical phase space of a particle, a point $(q,p)$ gives the value $aq+bp$ to every observable $aQ+bP$. In the same way, each point of the lattice assigns an outcome to every Pauli measurement, and the outcome is a linear function of the coordinates modulo $d$.

We say that a probability distribution on phase space \emph{explains} a set of contexts if it gives the correct probability to every outcome of these contexts, and we ask whether one distribution explains all contexts. This happens exactly when $W_\rho\ge0$, for any number of qudits, because $W_\rho$ is the only real function on phase space whose sums give the correct probabilities for every context (Corollary~\ref{cor:unique}). For a single qudit the question is stricter than the question of contextuality. There are $d+1$ maximal contexts with $d$ outcomes each, so there are $d^{\,d+1}$ ways to choose one outcome for each context, and only $d^2$ of them come from a point. For a qutrit there are $3^4=81$ choices, and only nine come from a point. Contextuality allows probability distributions on all $81$ choices, whereas we allow only distributions on the nine points.

Two facts support this choice. First, the restriction to points becomes automatic as soon as a second qudit is present. Two contexts of several qudits can share Pauli operators, and a choice of outcomes is consistent if both contexts give the same outcome to every operator that they share. For two or more qudits, every consistent choice of outcomes comes from a point of phase space~\cite{Delfosse}. We give a short proof in Section~\ref{sec:cat}.

Second, Schmid, Du, Selby and Pusey~\cite{SDSP} proved a uniqueness theorem that also covers the single qudit. They use the generalised noncontextuality of Spekkens~\cite{SpekkensCtx,Spekkens}, which requires that procedures with the same statistics in every experiment have the same description in the model. Consider the stabilizer states, the Pauli measurements and the \emph{Clifford unitaries}, which map Pauli operators to Pauli operators up to a phase. In odd dimension these operations have exactly one model that is noncontextual in this sense and respects the composition of operations, up to a relabelling of its states. The states of the model are the points of phase space, and the model represents each stabilizer state by its Wigner function. A Wigner-negative state has no place in the model.

How does phase space change? We associate a space with every state of $n$ qudits. If $W_\rho\ge0$, then the state is a probability distribution on the torus, and the torus is its space. If the state is Wigner negative, then its space consists of several copies of the torus. Each copy carries a probability distribution that explains some of the contexts, and we glue two copies along the contexts that both distributions explain. The gluing identifies the statistics of the shared contexts, and leaves the points of the copies separate.

\begin{figure}[t]
\centering
\begin{tikzpicture}[x=1cm,y=1cm,
  pt/.style={circle,fill=black!75,inner sep=1.3pt},
  vtx/.style={circle,inner sep=1.9pt},
  xcap/.style={circle,draw=red!70!black,fill=red!12,line width=0.7pt,minimum size=9pt,inner sep=0pt,path picture={\draw[red!70!black,line width=0.6pt] (path picture bounding box.south west)--(path picture bounding box.north east) (path picture bounding box.north west)--(path picture bounding box.south east);}},
  tag/.style={font=\footnotesize,align=center,text width=4.4cm}]
\begin{scope}[shift={(0,0)}]
  \draw[blue!70!black,thick] (-1.15,0)--(1.15,0) node[right,font=\scriptsize] {$Z$};
  \draw[green!45!black,thick] (0,-1.15)--(0,1.15) node[above,font=\scriptsize] {$X$};
  \draw[orange!90!black,thick] (-1.05,-1.05)--(1.05,1.05) node[above right=-2pt,font=\scriptsize] {$ZX$};
  \draw[violet,thick] (-1.05,1.05)--(1.05,-1.05) node[below right=-2pt,font=\scriptsize] {$ZX^2$};
  \foreach \i in {-1,0,1} \foreach \j in {-1,0,1} {\node[pt] at (0.8*\i,0.8*\j) {};}
  \node[tag] at (0,-1.95) {(a) four lines of\\ probability zero};
\end{scope}
\begin{scope}[shift={(4.9,0)}]
  \coordinate (A) at (90:1.25); \coordinate (B) at (210:1.25); \coordinate (C) at (330:1.25); \coordinate (O) at (0,0);
  \fill[black!8] (O)--(A)--(B)--cycle; \fill[black!15] (O)--(B)--(C)--cycle; \fill[black!22] (O)--(C)--(A)--cycle;
  \draw[black!65] (A)--(B)--(C)--cycle (O)--(A) (O)--(B) (O)--(C);
  \node[vtx,fill=blue!70!black,label={[font=\scriptsize]above:$Z$}] at (A) {};
  \node[vtx,fill=green!45!black,label={[font=\scriptsize]left:$X$}] at (B) {};
  \node[vtx,fill=orange!90!black,label={[font=\scriptsize]right:$ZX$}] at (C) {};
  \node[vtx,fill=violet,label={[font=\scriptsize,label distance=-1pt]below:$ZX^2$}] at (O) {};
  \node[tag] at (0,-1.95) {(b) the complex:\\ a hollow tetrahedron};
\end{scope}
\begin{scope}[shift={(9.8,0)}]
  \draw[black!35] (-1.2,-1.2) rectangle (1.2,1.2);
  \draw[black!60,-{Stealth[length=1.6mm]}] (-1.2,-1.2)--(0.1,-1.2); \draw[black!60,-{Stealth[length=1.6mm]}] (-1.2,1.2)--(0.1,1.2);
  \draw[black!60,-{Stealth[length=1.6mm]}] (-1.2,-1.2)--(-1.2,0.12); \draw[black!60,-{Stealth[length=1.6mm]}] (1.2,-1.2)--(1.2,0.12);
  \foreach \i in {-1,0,1} \foreach \j in {-1,0,1} {\node[pt] at (0.8*\i,0.8*\j) {};}
  \node[xcap] at (0.8,0) {}; \node[xcap] at (-0.8,0) {}; \node[xcap] at (0,0.8) {}; \node[xcap] at (0,-0.8) {};
  \node[tag] at (0,-1.95) {(c) the surface: a torus\\ with four crosscaps};
\end{scope}
\end{tikzpicture}
\caption{Three pictures of the strange state $(\ket1-\ket2)/\sqrt2$ of a qutrit. (a) The nine points of phase space, with the momentum on the horizontal axis, the position on the vertical axis and the origin in the centre. Each of the four lines through the origin corresponds to an outcome that never occurs, one for each context, and together the lines cover all nine points. (b) One vertex for each context. For any three contexts, some probability distribution on phase space explains them, so all four triangles are present. No distribution explains all four, so the interior is missing. (c) The square with opposite sides identified is a torus. Crossed circles mark a smallest set of points that we have to replace by crosscaps, that is, by M\"obius bands glued into the torus.}
\label{fig:strangeintro}
\end{figure}
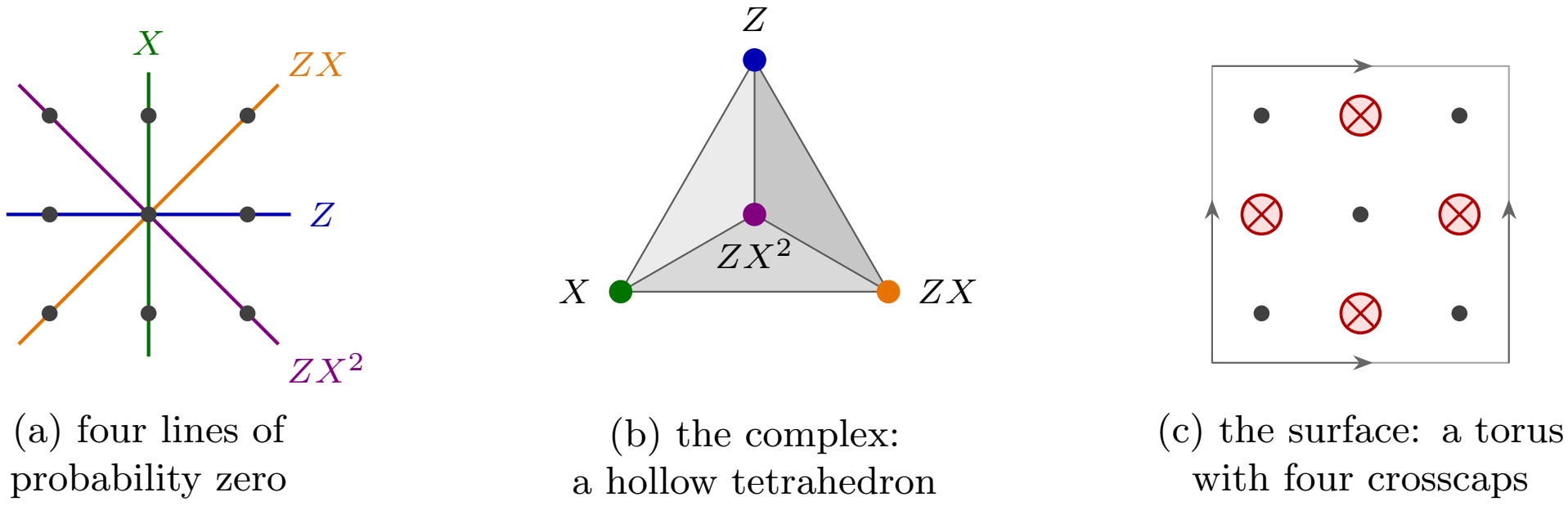

Let us see why the torus fails for the \emph{strange state} $\ket S=(\ket1-\ket2)/\sqrt2$ of a qutrit~\cite{Veitch}. An experimenter sees only the statistics of one context at a time, so we consider each context separately. A qutrit has four maximal contexts, the powers of $Z$, $X$, $ZX$ and $ZX^2$, where $Z$ measures the position and $X$ the momentum. The points of phase space that assign a given outcome to a context form a line of the $3\times3$ lattice, so the three outcomes of a context correspond to three parallel lines, and one of them passes through the origin (Figure~\ref{fig:strangeintro}(a)).

For the strange state, each line through the origin has probability $0$, and every other line has probability $\frac12$. For $Z$ this is clear, since $\ket S$ has no component along $\ket0$ and equal weights on $\ket1$ and $\ket2$. The other three contexts give the same numbers by symmetry. Indeed, some Clifford unitaries map $\ket S$ to itself, up to a phase, and carry the outcome $0$ of $Z$ to the outcome $0$ of another context. Every other context arises in this way. Could these numbers come from a probability distribution on the nine points? Every point lies on a line of probability $0$, so no point can carry any weight, and no such distribution exists. The Wigner function escapes the contradiction with the value $-\frac13$ at the origin and $\frac16$ at the other eight points. Its sum along a line through the origin is $-\frac13+\frac16+\frac16=0$, and its sum along any other line is $3\cdot\frac16=\frac12$.

However, any three of the four contexts have a common explanation. Suppose, for example, that we leave out $X$. The points where $X$ has outcome $0$ form the vertical line in Figure~\ref{fig:strangeintro}(a), and we put weight $\frac12$ on each of its two points other than the origin. Each of the other three contexts then sees the outcome $0$ with probability $0$ and the other two outcomes with probability $\frac12$, as required. Only $X$ sees wrong statistics, since the outcome $0$ now has probability $1$. Two contexts of one qudit always have a common explanation. A line of one context meets a line of the other in exactly one point, so the product of the two outcome distributions is a distribution on phase space.

These facts determine a shape. We draw one vertex for each context, and we join two, three or four vertices by an edge, a triangle or a solid tetrahedron if a single distribution explains these contexts. The result is a tetrahedron with four faces and no interior (Figure~\ref{fig:strangeintro}(b)). The negativity of the strange state looks like a hole.

The same construction works for every state. The vertices are the contexts that consist of the powers of a single Pauli operator. For several qudits there are larger contexts, but these need no vertices of their own. The statistics of a larger context are determined by the expectation values of its operators, and hence by the statistics of the vertices that it contains. The sets of contexts that a single distribution explains form a \emph{simplicial complex}, a shape built from points, edges, triangles and their higher analogues. Each copy of phase space in the space of the state, a \emph{sheet}, corresponds to a filled piece of the complex that is not part of a larger filled piece. The strange state has four sheets, one for each triangle. We say that two states have the same space when they have the same complex (Definition~\ref{def:space}).

How does the complex show negativity? We prove that a state is Wigner negative exactly when its complex has a \emph{hollow simplex}, that is, a set of at least three contexts that no single distribution explains, although one exists for every proper subset (Theorem~\ref{thm:hollow}). For the strange state the hollow simplex is the tetrahedron on all four contexts. For other states the hollow simplex can be a triangle, where every pair of contexts has a common explanation and the three contexts together have none.

Up to Clifford unitaries, one qutrit has exactly six spaces (Proposition~\ref{prop:sixspaces}). All six edges of the tetrahedron are present for every state, and by symmetry only the number of filled triangles counts. This number can be $0$, $1$, $2$, $3$ or $4$, and when all four triangles are filled the interior of the tetrahedron can be missing or present. The interior is present exactly when the Wigner function is non-negative.

The complex also distinguishes states that are equally negative. A standard measure of negativity is the \emph{mana}~\cite{Veitch}, the logarithm of the sum of the absolute values of the Wigner function. The Norrell state $(\ket1+\ket2)/\sqrt2$ has the same mana as the strange state, but only one of its four triangles is filled. If we shrink this triangle to a point, then the three edges to the fourth vertex remain, and all three join the same two points. Up to continuous deformation, they form two circles joined at a point. So the space of the Norrell state has a different shape from the hollow tetrahedron of the strange state.

For one qudit there is a second construction, which identifies points and gives a surface. We now start from one copy of phase space for each maximal context, and on each copy we choose a probability distribution with the correct statistics for its context. We choose the distributions so that they differ at as few phase points as possible. Where the distributions agree, we identify the points, so that all copies lie on a single torus. At the remaining points, different contexts need different weights.

We now regard the torus as an ordinary surface, a square with opposite sides identified, on which the phase points form a lattice. At each remaining point we attach a \emph{crosscap} to the torus, which means that we cut out a small disk and glue in a M\"obius band. The lines of the different contexts, which met at the old point, now cross the band at different points, so each context can have its own weight there.

The surface of a state with a non-negative Wigner function is the torus. The surface of a Wigner-negative state is a torus with at least two and at most $2d-2$ crosscaps, and for every $d$ some state attains the maximum (Theorem~\ref{thm:surface}). One crosscap is impossible for a simple reason. Each distribution has total weight $1$, so distributions that agree at all points but one also agree at the last point. The Norrell state has two crosscaps, and the strange state has four, the largest number for a qutrit (Figure~\ref{fig:strangeintro}(c)).

Where does the Wigner function itself come from? We obtain the Wigner function by gluing the statistics of the contexts, and Grothendieck's notion of a topology makes the gluing precise. In ordinary topology, open sets cover a space. A \emph{Grothendieck topology}~\cite{MM} starts from the coverings instead, and specifies which families of pieces cover an object, subject to a few consistency rules.

Our objects are the linear subspaces of the lattice. Each vector of the lattice labels a Pauli operator, so a subspace stands for a set of Pauli operators, and the contexts are the subspaces whose operators commute. We declare that each subspace is covered by the contexts that it contains, since an experimenter can only measure contexts. For one qutrit, for example, the whole phase space is covered by its four maximal contexts together with the zero subspace, in which any two of them meet.

Next we say which data live on the pieces. Each phase point assigns a joint outcome to the operators of a subspace, and the data on the subspace are the quasiprobability distributions, or signed distributions, on these joint outcomes. Data on the pieces of a cover are consistent if they agree wherever two pieces overlap. A kind of data is a \emph{sheaf} if consistent data on the pieces of a cover always glue in exactly one way. We show that the signed distributions form a sheaf, whereas probability distributions may fail to glue. The strange state is an example. The Wigner function is then the unique signed gluing of the measurement statistics.

The geometry also constrains what we can do with negativity. We say that a state is Wigner negative on a subspace of phase space if no single probability distribution on phase space explains the contexts inside the subspace. Two subspaces are orthogonal if every Pauli operator of one commutes with every Pauli operator of the other, as for the phase spaces of two different qudits. The \emph{negativity multiplicity} of a state is the largest number of mutually orthogonal subspaces on which the state is Wigner negative.

A \emph{stabilizer protocol} consists of Clifford unitaries, Pauli measurements, added stabilizer states and discarded qudits, and each step may depend on earlier outcomes and on random choices. A \emph{run} is one record of all outcomes and choices. We prove that the multiplicity cannot grow along a run. One qudit has multiplicity at most $1$, because a state of one qudit can be Wigner negative only on the whole phase space, and the whole phase space is not orthogonal to itself. In contrast, two qudits whose reduced states are both Wigner negative have multiplicity $2$. So no single run turns the first into the second, and the negativity of one qudit cannot be split (Theorem~\ref{thm:nosplit}).

\paragraph{Relation to earlier work.} Wootters~\cite{Wootters,GHW} defined discrete Wigner functions by the requirement that sums along the lines of phase space are outcome probabilities. Different assignments of outcomes to lines give different functions, and covariance under Clifford unitaries singles out the function of Gross~\cite{Gross,Zhu}. Our gluing is unique once we fix the same assignment.

Abramsky and Brandenburger~\cite{AB} introduced \emph{empirical models}, which are the compatible families of context statistics, and we use their notion throughout. They also interpret negative probabilities operationally, as ordinary probabilities on signed events~\cite{ABneg}. The comparison between distributions on global assignments and compatible families is standard~\cite{AB,OKI}. For Pauli measurements, the empirical models form the $\Lambda$ polytope of~\cite{ZOR,ZORH}.

Veitch, Ferrie, Gross and Emerson~\cite{VFGE} described the simplex of non-negative Wigner functions and showed that stabilizer protocols cannot convert many copies of a state inside the simplex into a pure state that is not a stabilizer state. Pure states that are not stabilizer states are called \emph{magic states}, and copies of a suitable magic state extend stabilizer protocols to universal quantum computation. If auxiliary states, or \emph{ancillas}, of at most two qudits with non-negative Wigner functions are added to stabilizer protocols, then the states whose copies suffice for universality are exactly the Wigner-negative states~\cite{Dec}. The ancillas are necessary, since there are Wigner-negative states from which no stabilizer protocol distils a pure magic state~\cite{dSZ,Luo}. The Wigner-negative states are also the states whose space differs from the torus.

Okay and Sheinbaum~\cite{OS} described the contexts by the isotropic subspaces of phase space, on which all Pauli operators commute. They showed that the compatible families of signed distributions on these contexts correspond to the real functions on phase space, and that the statistics of a state then correspond to its Wigner function. Our Theorem~\ref{thm:structure}(a) and Corollary~\ref{cor:unique} express their result as a sheaf condition. For continuous variables, contextuality and Wigner negativity are also equivalent~\cite{BCE,HB}.

We work with all linear subspaces of phase space, and we put a Grothendieck topology on these subspaces. The probability distributions on phase points then form a presheaf of their own, and this presheaf gives a criterion for negativity that includes the single qudit. To our knowledge this formulation is new, and so are the following notions. First, we introduce the \emph{profile} of a state, which extends mana from the whole of phase space to every subspace and so records where the negativity lies. We then divide the empirical models into strata. Two models lie in the same stratum if single probability distributions explain them on the same subspaces. Second, we introduce the complex of a state and the surface of a one-qudit state. Third, we introduce the negativity multiplicity and its consequence for one qudit.

The paper is organised as follows. Section~\ref{sec:cat} defines the discrete Wigner function, builds the Grothendieck topology one notion at a time and derives the Wigner function by gluing. A reader who is not interested in sheaves can skip Steps~3 and~4 there, apart from the description of the empirical models in Theorem~\ref{thm:structure}(b). Section~\ref{sec:moduli} studies the geometry of all empirical models. Sections~\ref{sec:space} and~\ref{sec:gradation} construct and classify the spaces of states, Section~\ref{sec:surface} constructs the surface, and Section~\ref{sec:ops} treats stabilizer protocols. A forthcoming paper derives further limits on stabilizer protocols.

% =====================================================================
\section{Categorifying the Wigner function}\label{sec:cat}

In this section we build the Wigner function by gluing. For this purpose we replace the set of phase points by a category, whose objects are the subspaces of phase space, and we attach data to every subspace. Each step introduces one notion.

\subsection{Step 0: phase space}

Let $d$ be an odd prime, $n\ge1$, $\omega=e^{2\pi i/d}$ and $\tau=\omega^{(d+1)/2}$. Then $\tau^2=\omega$. Phase space is $V=\Zd^{2n}$. A point $u=(p,q)$ has a momentum $p\in\Zd^n$ and a position $q\in\Zd^n$, and the symplectic form of $u$ and $v=(p',q')$ is $\sym{u}{v}=p\cdot q'-q\cdot p'$. Let $X\ket x=\ket{x+1}$ and $Z\ket x=\omega^x\ket x$ on each qudit, and let $Z^pX^q$ be the product of the operators $Z^{p_i}X^{q_i}$ on the $n$ qudits. The Weyl operators $T_u=\tau^{-p\cdot q}Z^pX^q$ are the Pauli operators with a fixed choice of phase. They satisfy $T_uT_v=\tau^{\sym{u}{v}}T_{u+v}$, so $T_u$ and $T_v$ commute exactly when $\sym{u}{v}=0$.

A state of $n$ qudits is a \emph{density operator}, that is, a positive operator $\rho$ of trace $1$ on $(\C^d)^{\otimes n}$. A unit vector $\ket\psi$ gives the \emph{pure state} $\proj\psi$, for which we also write $\ket\psi$, and $\mathbf1/d^n$ is the \emph{maximally mixed state}. The expectation value of an operator $T$ in the state $\rho$ is $\Tr(\rho T)$.

The Weyl operators form an orthogonal basis of the operators, so their expectation values determine the state. These expectation values form the \emph{characteristic function} $\chi_\rho(u)=\Tr(\rho T_u)$ of a state $\rho$. The Wigner function~\cite{Gross} is its Fourier transform,
\begin{equation}\label{eq:wigner}
W_\rho(r)=d^{-2n}\sum_{u\in V}\omega^{-\sym{u}{r}}\chi_\rho(u),\qquad \chi_\rho(u)=\sum_{r\in V}\omega^{\sym{u}{r}}W_\rho(r).
\end{equation}
The function $W_\rho$ is real and sums to $1$. The second formula says that the expectation of $T_u$ is an average of the values $\omega^{\sym{u}{r}}$ over phase points $r$, weighted by $W_\rho(r)$. So a phase point is a candidate assignment of values to all Pauli operators. The point $r$ assigns the outcome $\sym{u}{r}$ to $T_u$. For one qudit, for example, the point $r=(p,q)$ assigns the outcome $q$ to $Z$ and the outcome $-p$ to $X$.

For the strange state $\ket S=(\ket1-\ket2)/\sqrt2$ the characteristic function is $1$ at $u=0$ and $-\frac12$ at the other eight vectors. At the origin all phases in~\eqref{eq:wigner} are $1$, and at any other point the eight phases with $u\ne0$ sum to $-1$. So $W_S(0)=\frac19\big(1-\frac82\big)=-\frac13$ and $W_S(r)=\frac19\big(1+\frac12\big)=\frac16$ for $r\ne0$. With a negative weight at the origin, the average is no longer the mean of a probability distribution.

\subsection{Step 1: a context sees a quotient of phase space}

A subspace $I\subseteq V$ is \emph{isotropic} if $\sym{u}{v}=0$ for $u,v\in I$. Then the operators $T_u$ with $u\in I$ commute and can be measured together, and we call $I$ a \emph{context}. The maximal contexts are the Lagrangian subspaces, of dimension $n$.

A joint measurement of a context gives an outcome $\lambda(u)\in\Zd$ for every $u\in I$, where $\omega^{\lambda(u)}$ is the observed eigenvalue of $T_u$. Inside a context $T_uT_v=T_{u+v}$, so the outcomes add, $\lambda(u+v)=\lambda(u)+\lambda(v)$. A joint outcome is therefore a linear functional on $I$, an element of $D(I)=\Hom(I,\Zd)$. The projector onto the outcome $\lambda$ is $\Pi(I,\lambda)=|I|^{-1}\sum_{u\in I}\omega^{-\lambda(u)}T_u$, and we write $p_\rho(I,\lambda)=\Tr(\rho\,\Pi(I,\lambda))$ for the probability of $\lambda$ in the state $\rho$.

A phase point $r$ also gives a joint outcome for $I$, the restriction $\res{\sym{\cdot}{r}}{I}$ of the functional $u\mapsto\sym{u}{r}$. Which points give the same outcome? The answer involves the orthogonal complement $I\perpc=\{v\in V:\sym{u}{v}=0\text{ for all }u\in I\}$, which contains $I$, and equals $I$ when $I$ is maximal.

\begin{lemma}\label{lem:context}
Let $I$ be a context.
\begin{enumerate}[label=(\alph*)]
\item The map $r\mapsto\res{\sym{\cdot}{r}}{I}$ from $V$ to $D(I)$ is surjective, and its fibres are the cosets of $I\perpc$. So $D(I)\cong V/I\perpc$.
\item The outcome distribution of $I$ is the marginal of the Wigner function along this map, that is, $p_\rho(I,\lambda)=\sum_{r\mapsto\lambda}W_\rho(r)$. Equivalently, it is the Fourier transform of $\res{\chi_\rho}{I}$.
\item For contexts $I'\subseteq I$, the distribution of $I'$ is the marginal of that of $I$ along restriction $D(I)\to D(I')$.
\end{enumerate}
\end{lemma}

\begin{proof}
(a) Every functional on $I$ extends to $V$, and the form is non-degenerate, so the extension is $\sym{\cdot}{r}$ for some $r$. Two points give the same functional on $I$ exactly when their difference lies in $I\perpc$.

(b) The formula for $\Pi(I,\lambda)$ gives $p_\rho(I,\lambda)=|I|^{-1}\sum_{u\in I}\omega^{-\lambda(u)}\chi_\rho(u)$, which is the Fourier transform of $\res{\chi_\rho}{I}$. We insert the second formula of~\eqref{eq:wigner} and obtain
\[
p_\rho(I,\lambda)=\sum_{r\in V}W_\rho(r)\,\frac1{|I|}\sum_{u\in I}\omega^{\sym{u}{r}-\lambda(u)}.
\]
By the orthogonality of characters, the average over $I$ is $1$ if $r$ gives the outcome $\lambda$, and $0$ otherwise.

(c) A point gives the outcome $\lambda'$ on $I'$ exactly when its outcome on $I$ restricts to $\lambda'$. So we group the sum in (b) according to the outcomes on $I$.
\end{proof}

For $I'\subseteq I$ the maps of part (a) form a commutative triangle, and part (c) is the corresponding statement for distributions.
\[
\begin{tikzcd}[column sep=small]
& V \arrow[dl] \arrow[dr] &\\
D(I)\cong V/I\perpc \arrow[rr] && D(I')\cong V/I'^{\perp}
\end{tikzcd}
\]
The two maps from $V$ send a phase point to the outcomes that the point assigns, and the horizontal map forgets the outcomes of the operators outside $I'$. So a context sees only the quotient $V/I\perpc$, a coarse-grained phase space in which we identify the points of each coset of $I\perpc$. For one qudit the maximal contexts are the $d+1$ lines through the origin, and $I\perpc=I$. The outcome probabilities of a line are the sums of $W_\rho$ along the $d$ lines parallel to the given line. These sums are probabilities for every state, even though $W_\rho$ may be negative.

\subsection{Step 2: arrange the subspaces into a category}

How can we speak of a state on all of phase space and on all contexts at once? We need one category that contains both. Let $\Sub(V)$ be the set of all subspaces of $V$, ordered by inclusion and viewed as a category with one arrow $K'\to K$ when $K'\subseteq K$.

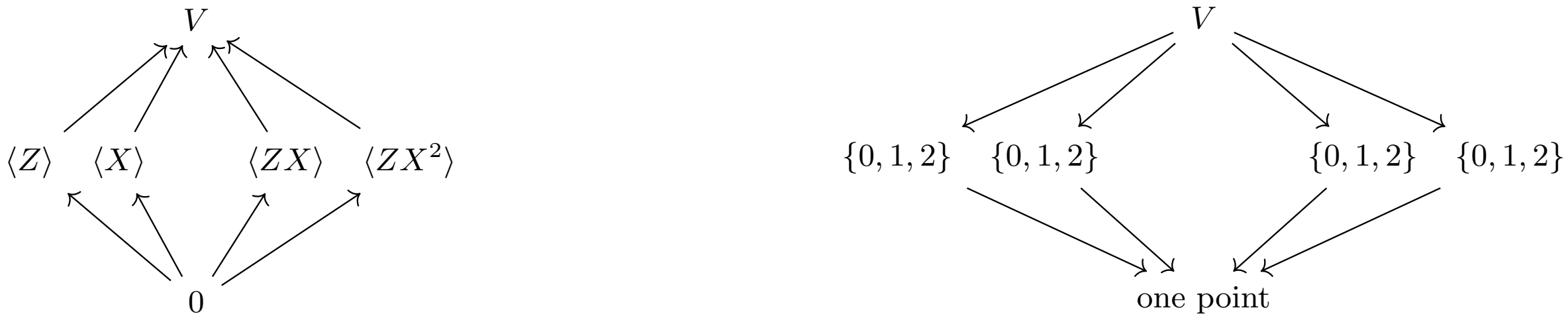
\begin{figure}[t]
\centering
\begin{tikzcd}[column sep=0.1em,row sep=2.2em,cells={font=\footnotesize}]
&& V && \\
\langle Z\rangle \arrow[urr] & \langle X\rangle \arrow[ur] && \langle ZX\rangle \arrow[ul] & \langle ZX^2\rangle \arrow[ull]\\
&& 0 \arrow[ull] \arrow[ul] \arrow[ur] \arrow[urr] &&
\end{tikzcd}\hfill
\begin{tikzcd}[column sep=0.1em,row sep=2.2em,cells={font=\footnotesize}]
&& V \arrow[dll] \arrow[dl] \arrow[dr] \arrow[drr] && \\
\{0,1,2\} \arrow[drr] & \{0,1,2\} \arrow[dr] && \{0,1,2\} \arrow[dl] & \{0,1,2\} \arrow[dll]\\
&& \text{one point} &&
\end{tikzcd}
\caption{The category $\Sub(V)$ of one qutrit (left) and the presheaf $D$ of outcome spaces (right). On the left an arrow is an inclusion, and $\langle A\rangle$ is the line of the Pauli operator $A$. The presheaf reverses the arrows. Here $D(V)\cong V$ is the set of the nine phase points, and an arrow sends a phase point to the outcome that the point assigns to the context.}
\label{fig:presheaf}
\end{figure}

A \emph{presheaf} describes data that we can restrict from a subspace to every smaller subspace. More precisely, a presheaf $G$ assigns a set $G(K)$ to each subspace $K$ and a restriction map $G(K)\to G(K')$, written $x\mapsto\res{x}{K'}$, to each inclusion $K'\subseteq K$. Restriction in two steps must agree with restriction in one step. Figure~\ref{fig:presheaf} shows a first example, the outcome spaces $D(K)=\Hom(K,\Zd)$ of the subspaces of one qutrit.

A state also gives data on every subspace. The data on $K$ are the expectation values $\chi_\rho(u)$ with $u\in K$, and restriction is restriction of functions. The following definition introduces three presheaves of this kind, for signed distributions ($F$), probability distributions ($P$) and quantum states ($Q$).

\begin{definition}\label{def:presheaves}
For $K\in\Sub(V)$, let $F(K)$ be the set of functions $\chi\colon K\to\C$ with $\chi(0)=1$ and $\chi(-u)=\overline{\chi(u)}$. The \emph{$K$-transform} of $\chi$ is the real function $\tilde\chi_K(\lambda)=|K|^{-1}\sum_{u\in K}\omega^{-\lambda(u)}\chi(u)$ on $D(K)\cong V/K\perpc$; it sums to $1$. Let
\begin{itemize}
\item $P(K)\subseteq F(K)$ be the set of $\chi$ whose $K$-transform is non-negative, and
\item $Q(K)\subseteq F(K)$ be the set of $\chi$ that are restrictions to $K$ of characteristic functions of density operators.
\end{itemize}
\end{definition}

The characteristic function of a state satisfies the two conditions on $\chi$, since $T_0=\mathbf1$ and $T_{-u}=T_u^\dagger$. The first condition gives the $K$-transform total mass $1$, and the second makes the transform real. The identification $D(K)\cong V/K\perpc$ holds as in Lemma~\ref{lem:context}(a), whose proof does not use that $I$ is isotropic. In the same way, restriction from $K$ to $K'$ is marginalisation of the $K$-transform along $D(K)\to D(K')$. Hence restriction maps $P(K)$ to $P(K')$, and $F$, $P$ and $Q$ are presheaves. For $K'\subseteq K$ the inclusions commute with restriction, as in the following diagram.
\[
\begin{tikzcd}
P(K) \arrow[r,hook] \arrow[d] & F(K) \arrow[d] & Q(K) \arrow[l,hook'] \arrow[d]\\
P(K') \arrow[r,hook] & F(K') & Q(K') \arrow[l,hook']
\end{tikzcd}
\]
Here $F(K)$ is the set of normalised signed distributions on $V/K\perpc$, written in Fourier space, and $P(K)$ is the set of probability distributions on $V/K\perpc$. For $K=V$ the transform is the Wigner function. So $P(V)$ is the simplex of probability distributions on phase space, whose elements we call classical states, and $Q(V)$ is the set of quantum states.

Classical and quantum states give the same data on every context $I$. Indeed, $Q(I)\subseteq P(I)$ by Lemma~\ref{lem:context}(b). Conversely, a probability distribution $p$ on $D(I)$ is the outcome distribution of the state $\sum_\lambda p(\lambda)\,\Pi(I,\lambda)/\Tr\Pi(I,\lambda)$, since the projectors $\Pi(I,\lambda)$ are non-zero and mutually orthogonal. So $P(I)=Q(I)$, and $P$ and $Q$ differ only on subspaces that are not isotropic.

The non-isotropic subspaces also have a physical meaning. If $V=V_A\oplus V_B$ splits into the phase spaces of two subsystems, then $Q(V_A)$ is the set of reduced states of $A$, and the $K$-transform on $V_A$ is the Wigner function of the reduced state. More generally, a subspace on which the form is non-degenerate is called \emph{symplectic}. Such a subspace is the phase space of a subsystem in some Clifford frame, that is, after we apply a suitable Clifford unitary.

\subsection{Step 3: cover each subspace by its contexts}\label{sec:coverstep}

An experimenter can only measure the contexts inside $K$. In which sense do these contexts determine a state on $K$? A Grothendieck topology makes the question precise by declaring which families of subspaces cover a given subspace. Data on a subspace restrict to all smaller subspaces, so we may assume that a family contains the smaller subspaces as well. A \emph{sieve} on $K$ is a set of subspaces of $K$ closed under passing to smaller subspaces, and the maximal sieve consists of all subspaces of $K$. Write $\Iso(K)$ for the sieve of isotropic subspaces of $K$, and $J(K)$ for the set of sieves that we declare to cover $K$.

\begin{definition}\label{def:J}
A sieve $S$ on $K$ is \emph{covering}, $S\in J(K)$, if it contains $\Iso(K)$.
\end{definition}

\begin{proposition}\label{prop:site}
$J$ is a Grothendieck topology on $\Sub(V)$. That is, the maximal sieve covers. If $S$ covers $K$ and $K'\subseteq K$, then $\{U\in S:U\subseteq K'\}$ covers $K'$. If $S$ covers $K$ and a sieve $R$ on $K$ restricts to a covering sieve of every $U\in S$, then $R$ covers $K$.
\end{proposition}

\begin{proof}
The maximal sieve contains every subspace of $K$, and in particular the isotropic ones. The second statement holds because isotropic subspaces of $K'$ are isotropic subspaces of $K$. For the third, each $I\in\Iso(K)$ lies in $S$, and $R$ restricted to $I$ contains $\Iso(I)\ni I$, so $I\in R$.
\end{proof}

A category with a Grothendieck topology is called a \emph{site}. All subspaces of a context are isotropic, so only the maximal sieve covers a context, and a context cannot be refined. Every other subspace, and in particular $V$, is covered by the contexts that the subspace contains. For one qutrit, the four lines through the origin and the zero subspace together cover the plane $V$.

A presheaf $G$ is a \emph{sheaf} if, for every covering sieve $S$ of $K$, every family $(x_U)_{U\in S}$ with $x_U\in G(U)$ and $\res{x_U}{U'}=x_{U'}$ for $U'\subseteq U$ comes from exactly one $x\in G(K)$. So consistent data on the pieces of a cover glue in exactly one way. It suffices to check the condition for the smallest covering sieve $\Iso(K)$ of each $K$. Indeed, a consistent family on a larger covering sieve $S$ contains a family on $\Iso(K)$, which glues to a unique $x\in G(K)$. For $U\in S$ the data $\res{x}{U}$ and $x_U$ agree on all contexts in $U$, so they are equal. For $\Iso(K)$ the condition is
\begin{equation}\label{eq:sheafcond}
G(K)\xrightarrow{\ \sim\ }\varprojlim_{I\in\Iso(K)}G(I).
\end{equation}
The inverse limit on the right is the set of consistent families $(x_I)$ on the contexts in $K$. We can also state the condition as an equaliser. The presheaf $G$ is a sheaf when, for every $K$, the first map in
\[
\begin{tikzcd}[column sep=large]
G(K) \arrow[r] & \displaystyle\prod_{I\in\Iso(K)}G(I) \arrow[r,shift left] \arrow[r,shift right] & \displaystyle\prod_{I'\subseteq I}G(I')
\end{tikzcd}
\]
is a bijection onto the families on which the two parallel maps agree. The first map restricts to every context. For a pair $I'\subseteq I$, one parallel map sends the family $(x_I)$ to $\res{x_I}{I'}$ and the other to $x_{I'}$, so the maps agree exactly on the consistent families.

\subsection{Step 4: glue, and find the empirical models}

If a presheaf is not a sheaf, then we can take the consistent families themselves as new data. For any presheaf $G$, the right-hand side of~\eqref{eq:sheafcond} defines a sheaf $G^a(K)=\varprojlim_{I\in\Iso(K)}G(I)$, the \emph{sheafification} of $G$. An element of $G^a(K)$ is a family of data on the contexts inside $K$ that agree where the contexts overlap. On a context such a family is determined by its largest member, so $G^a$ equals $G$ on contexts. The map $G\to G^a$ sends an element of $G(K)$ to the family of its restrictions. This map makes $G^a$ the universal sheaf that receives a map from $G$, which means that every map from $G$ to a sheaf $H$ factors through $G^a$ in exactly one way.
\[
\begin{tikzcd}
G \arrow[r] \arrow[dr] & G^a \arrow[d,dashed,"\exists!"]\\
& H
\end{tikzcd}
\]
We now apply this construction to $F$, $P$ and $Q$. The elements of $G(V)$ are called the \emph{global sections} of $G$.

\begin{theorem}\label{thm:structure}
\begin{enumerate}[label=(\alph*)]
\item $F$ is a sheaf.
\item $P$ and $Q$ have the same sheafification $E$. Its global sections $E(V)$ are the empirical models, that is, the families of probability distributions on the outcome spaces $D(I)$ of all contexts that are compatible under marginalisation. Concretely, $E(K)$ is the set of $\chi\in F(K)$ whose restriction to every context in $K$ lies in $P$.
\item $P(V)$ and $Q(V)$ lie in $E(V)$, and $P(V)\cap Q(V)$ is the set of states with $W_\rho\ge0$. Neither $P$ nor $Q$ is a sheaf.
\end{enumerate}
\end{theorem}

\begin{proof}
(a) Let $(\chi_I)$ be a compatible family on the contexts of $K$. Each $u\in K$ spans an isotropic subspace $\langle u\rangle$, and we set $\chi(u)=\chi_{\langle u\rangle}(u)$. If $u$ lies in a context $I$, then $\langle u\rangle\subseteq I$, so compatibility gives $\chi(u)=\chi_I(u)$. Hence $\chi$ restricts to the family, and no other function on $K$ does. The function $\chi$ lies in $F(K)$, since the conditions on $\chi(0)$ and $\chi(-u)$ hold on each line $\langle u\rangle$.

(b) The sheafifications agree because $P(I)=Q(I)$ on contexts. By Lemma~\ref{lem:context}, a compatible family of elements of $P(I)$ is a compatible family of distributions on the $D(I)$. By part (a), such a family is the same as one function $\chi\in F(K)$ whose restriction to every context lies in $P$.

(c) Restrictions of elements of $P(V)$ and $Q(V)$ to a context $I$ lie in $P(I)=Q(I)$, so $P(V)$ and $Q(V)$ lie in $E(V)$. The intersection consists of quantum states whose $V$-transform $W_\rho$ is non-negative. A state with a negative Wigner value lies in $Q(V)\setminus P(V)$. For every $d$ and $n$ the state proportional to $\mathbf1-A(0)$ is an example, where $A(0)\colon\ket x\mapsto\ket{-x}$ is the parity operator, since the Wigner function of this state is $-d^{-n}$ at the origin. The point mass at a phase point lies in $P(V)$, but its operator $d^{-n}\sum_u\omega^{-\sym{u}{r}}T_u$, which is conjugate to $A(0)$ by a Weyl operator, has eigenvalue $-1$, so it is not in $Q(V)$. These two examples show that $P(V)$ and $Q(V)$ are both strictly smaller than $E(V)$, and hence neither $P$ nor $Q$ is a sheaf.
\end{proof}

Part (a) says that consistent signed distributions on the contexts always glue in exactly one way, whereas by part (c) probability distributions and quantum states may fail to glue. For the strange state, the only gluing of the probability distributions on the four lines is $W_S$, which is negative at the origin. For a point mass on phase space, each context has the statistics of some quantum state, but no single quantum state serves all contexts.

\begin{figure}[t]
\centering
\includegraphics[width=0.95\textwidth]{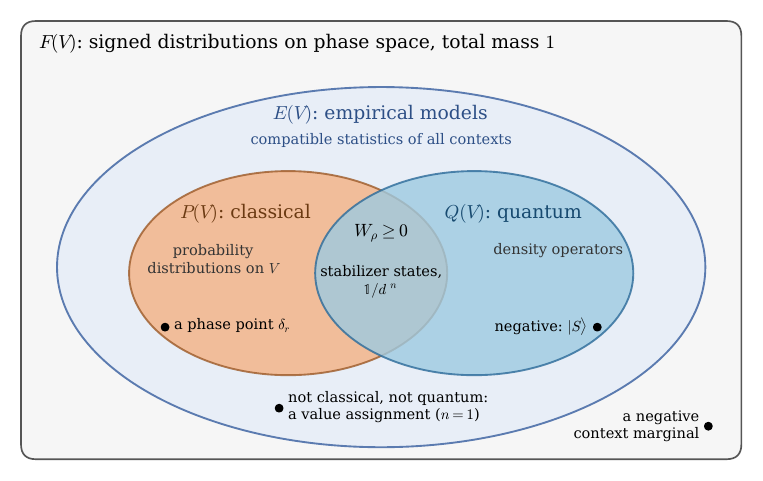}
\caption{Four sets of functions on phase space $V$. Through the Wigner function every state, classical or quantum, is a real function on $V$ with total mass $1$. Classical and quantum states both give a probability distribution on every measurement context, so both are empirical models. They overlap in the states with non-negative Wigner function; the quantum states outside the overlap are the Wigner-negative states. Each region is marked with an example.}
\label{fig:venn}
\end{figure}

We can summarise the theorem in one diagram of presheaves,
\[
\begin{tikzcd}
P\cap Q \arrow[r,hook] \arrow[d,hook] & P \arrow[d,hook] &\\
Q \arrow[r,hook] & E \arrow[r,hook] & F
\end{tikzcd}
\]
in which $E$ and $F$ are sheaves and both maps into $E$ are sheafifications. Over a context the four presheaves of the square coincide. Figure~\ref{fig:venn} shows the sections over $V$. The sets $P(V)$ and $Q(V)$ of classical and quantum states both lie in $E(V)$. They overlap in the states with non-negative Wigner function, among them the stabilizer states and the maximally mixed state, and neither set contains the other. The Wigner-negative states form the part of $Q(V)$ outside $P(V)$.

Finally, $E(V)$ is larger than the union of the two sets. For one qudit, for example, we can choose one outcome for each line such that no phase point gives all the chosen outcomes. For a qutrit we can take the outcomes of the origin on three lines and a different outcome on the fourth. In the resulting empirical model each chosen outcome is certain. Hence the model is not classical. The model is also not quantum, since no state gives certain outcomes for both $Z$ and $X$.

The same picture holds over every subspace $K$ that is not a context.

\subsection{Step 5: the Wigner function is descent}

In geometry, compatible data on the pieces of a cover \emph{descend} to the covered space if they come from data on that space. Here the covered space is phase space, the pieces are the contexts, and the data on a context are its outcome distribution. A function on phase space has a marginal on the context $I$, given by its sums over the cosets of $I\perpc$ (Lemma~\ref{lem:context}). Part (a) of Theorem~\ref{thm:structure}, applied to $K=V$, says that the statistics of a state descend, in exactly one way, to a signed distribution.

\begin{corollary}[Unique signed gluing]\label{cor:unique}
For every state $\rho$, the outcome distributions of all contexts are the marginals of exactly one signed distribution on phase space, namely $W_\rho$. They are the marginals of a probability distribution on phase space if and only if $W_\rho\ge0$.
\end{corollary}

The second statement follows from the first, because a probability distribution with the correct marginals is also a signed one and must equal $W_\rho$. Once we label outcomes by cosets as in Lemma~\ref{lem:context}, the Wigner function therefore involves no further choice. It is the unique descent of the context statistics to phase space, provided that we allow negative weights. Uniqueness expresses the tomographic completeness of the stabilizer measurements, which means that the statistics of all contexts determine the state. The existence of a signed gluing is the counterpart on phase space of the negative-probability theorem of~\cite[Theorem~5.9]{AB}, which gives a signed distribution on the joint outcomes of all measurements. Here the distribution lives on the phase points alone. The identification of the gluing with the Wigner function is due to~\cite{OS}.

For one qudit, other assignments of outcomes to the translates of each line give other Wigner functions~\cite{GHW}. Clifford covariance, the requirement that Clifford unitaries act on Wigner functions by permuting the phase points, singles out the function of Gross~\cite{Gross,Zhu}.

We now rephrase the corollary as a statement about limits. We first glue outcomes, and then distributions. Apply the presheaf $D$ of outcome spaces to the contexts. A compatible family of outcomes, one for each context, gives each vector $u$ a single value, the outcome of $T_u$. The family is therefore a function on $V$ that is linear on every isotropic subspace, a \emph{value assignment}. For $n\ge2$ every value assignment is linear on all of $V$~\cite{Delfosse}. Since the form is non-degenerate, the value assignment is then $\sym{\cdot}{r}$ for a unique phase point $r$. The limit of the outcome spaces is the set of compatible families, so
\begin{equation}\label{eq:Vlimit}
V\;\cong\;\varprojlim_{I\in\Iso(V)}D(I)\qquad(n\ge2).
\end{equation}

The proof that a second qudit forces linearity is remarkably short. Let $\gamma$ be a value assignment, and let $\delta(u,v)=\gamma(u+v)-\gamma(u)-\gamma(v)$, which measures the failure of additivity. If $\sym uv=0$, then $u$ and $v$ lie in a common context and $\delta(u,v)=0$. We have to show that $\delta(u,v)=0$ also when $\sym uv\ne0$. In this case the vectors orthogonal to both $u$ and $v$ form a symplectic subspace of dimension $2n-2$. Since $n\ge2$, this subspace contains vectors $w$ and $w'$ with $\sym w{w'}=-\sym uv$. Consider the square
\[
\begin{tikzcd}[row sep=1.4em,column sep=2.6em]
u \arrow[r,dash] & w \arrow[r,dash] & u+w \arrow[d,dash]\\
v \arrow[r,dash] & w' \arrow[r,dash] & v+w' \arrow[d,dash]\\
u+v \arrow[r,dash] & w+w' \arrow[r,dash] & u+v+w+w'
\end{tikzcd}
\]
in which the first two entries of each row, and of the last column, add up to the last entry. The three rows and the last column lie in contexts. For the last column, this holds because $\sym{u+w}{v+w'}=\sym uv+\sym w{w'}=0$. So $\gamma$ is additive along the three rows and along the last column, and we obtain
\[
\gamma(u+v)+\gamma(w+w')=\gamma(u+w)+\gamma(v+w')=\gamma(u)+\gamma(w)+\gamma(v)+\gamma(w').
\]
Hence $\delta(u,v)=-\delta(w,w')$. The same $w$ and $w'$ also serve for $-u$ and $-v$, so $\delta(-u,-v)=\delta(u,v)$. But $\gamma$ is linear on every line, so $\delta(-u,-v)=-\delta(u,v)$. Therefore $2\delta(u,v)=0$, and $\delta(u,v)=0$ since $d$ is odd.

So for $n\ge2$ the outcome spaces of the contexts determine phase space, and we can ask whether distributions behave in the same way. Let $\Dist(X)$ be the probability distributions on a finite set $X$ and $\Sgn(X)$ the signed distributions of total mass $1$. We can combine distributions with the limit~\eqref{eq:Vlimit} in two orders. The limit followed by distributions gives one distribution on phase space, whereas the opposite order gives a compatible family with one distribution for each context. Taking marginals leads from the first to the second and defines the horizontal comparison maps in
\begin{equation}\label{eq:comparison}
\begin{tikzcd}[column sep=large]
P(V)=\Dist\big(\varprojlim_I D(I)\big) \arrow[r,hook] \arrow[d,hook] & \varprojlim_I \Dist\big(D(I)\big)=E(V) \arrow[d,hook]\\
\Sgn\big(\varprojlim_I D(I)\big) \arrow[r,"\sim"] & \varprojlim_I \Sgn\big(D(I)\big)=F(V)
\end{tikzcd}
\end{equation}
The vertical maps are inclusions. The bottom map is a bijection by Theorem~\ref{thm:structure}(a), and its inverse sends an empirical model to its Wigner function. Hence the top map is injective. The top map is not surjective, because some quantum states lie outside $P(V)$ by Theorem~\ref{thm:structure}(c). In the simplicial approach to contextuality the analogous map is called $\Theta$~\cite{OKI}.

A quantum state is a point of $E(V)$, and the state is \emph{Wigner negative} if its Wigner function takes a negative value, that is, if the state is not in the image of the top map. In these terms, signed measures commute with the limit that reconstructs phase space from the contexts. Probability measures do not, and the Wigner-negative states are the quantum states in the gap. For $n\ge2$ the value assignments are the phase points, so a point of $E(V)$ outside $P(V)$ has no joint distribution on value assignments and is contextual in the sense of~\cite{AB}. This recovers the equivalence of contextuality and negativity~\cite{Howard,Delfosse}.

Wigner negativity is a stronger property than \emph{magic}, which means that a state is not a mixture of stabilizer states. Every Wigner-negative state has magic, because stabilizer states have non-negative Wigner functions and hence so do their mixtures. For pure states the converse holds, because the only pure states with $W_\rho\ge0$ are the stabilizer states. This is the finite-dimensional version of Hudson's theorem~\cite{Gross}. For mixed states the converse fails, since some states with $W_\rho\ge0$ are not mixtures of stabilizer states~\cite{VFGE}. No pure magic state can be distilled from such states~\cite{VFGE}, that is, prepared from many copies by a stabilizer protocol. In this paper we study negativity, and we call every state with $W_\rho\ge0$ classical, whether or not the state has magic.

\begin{remark}[One qudit]\label{rem:single}
For $n=1$ the maximal contexts are the $d+1$ lines through the origin, which meet only in $0$. We can choose the outcomes of different lines independently, so $\varprojlim D(I)$ has $d^{\,d+1}$ points in place of $d^2$, and $E(V)$ is the product of $d+1$ simplices, one for the outcome distribution of each line. In the left column of~\eqref{eq:comparison} we must then replace $\varprojlim_I D(I)$ by $V$. The bottom map is still a bijection by Theorem~\ref{thm:structure}(a), and Corollary~\ref{cor:unique} holds as stated. The statistics of one qudit always have a joint distribution on the value assignments, so they are noncontextual in the sense of~\cite{AB}. The two notions of a classical explanation correspond to the first two sets in the diagram
\[
\begin{tikzcd}[column sep=large]
\Dist(V) \arrow[r,hook] & \Dist\Big(\displaystyle\prod_{\ell}D(\ell)\Big) \arrow[r,two heads] & \displaystyle\prod_{\ell}\Dist\big(D(\ell)\big)=E(V),
\end{tikzcd}
\]
where $\ell$ runs over the $d+1$ lines. An explanation of an element of $E(V)$ is a preimage in one of these two sets. The second map is surjective, since the product of the distributions is a preimage, so contextuality in the sense of~\cite{AB} does not occur.

The strange state separates the two notions. Its product distribution has weight $\frac1{16}$ on each of the $16$ value assignments that avoid the outcome $0$ on all four lines. None of these is a phase point, since every phase point lies on one of the four lines and gives this line the outcome $0$. The composite of the two maps in the diagram is the top map of~\eqref{eq:comparison} for one qudit. It is not surjective, and the Wigner-negative states are the quantum states outside its image. If we adjoin a second qudit in a stabilizer state, the Wigner function is multiplied by a non-negative function. So negativity survives, and we are in the case $n=2$, where it agrees with contextuality.
\end{remark}

\subsection{The cover of phase space}\label{sec:cover}

We now draw the diagram~\eqref{eq:comparison} as a cover. For a Wigner-negative state no probability distribution on $V$ has the correct marginals on all contexts, so we give each maximal context its own copy of phase space. Let $\Lambda$ be the set of Lagrangian subspaces. The cover $X=V\times\Lambda$ of phase space has one copy $V\times\{L\}$ of $V$, a \emph{sheet}, for each $L\in\Lambda$. The outcomes of $L$ correspond to the cosets of $L$, since $L\perpc=L$, and each coset has $d^n$ points. On the sheet of $L$, we spread the probability of each outcome uniformly over its coset,
\begin{equation}
\mu_L(r)=d^{-n}\,p_\rho\big(L,\res{\sym{\cdot}{r}}{L}\big).
\end{equation}
Each $\mu_L$ is a probability distribution on $V$. The distribution $\mu_L$ is the Wigner function of $\rho$ dephased in the context $L$, that is, of the state after a measurement of $L$ whose outcome we do not record. So every state, even a Wigner-negative state, gives a probability distribution on each sheet of the cover $X$. Summing the sheets and subtracting a constant recovers the Wigner function (Appendix~\ref{app:proofs}),
\begin{equation}\label{eq:sheets}
W_\rho=\frac{1}{c_n}\sum_{L\in\Lambda}\mu_L-d^{-n},\qquad c_n=\prod_{i=1}^{n-1}(d^i+1).
\end{equation}
Each non-zero vector lies in $c_n$ Lagrangian subspaces, which explains the factor $1/c_n$. The zero vector lies in all of them, and the constant $d^{-n}$ removes its excess contribution. For $n=1$ we have $c_1=1$, and~\eqref{eq:sheets} is the formula of Wootters~\cite{Wootters,GHW}, which expresses the Wigner function at a point through the probabilities of the $d+1$ lines through the point.

\begin{figure}[t]
\centering
\includegraphics[width=\textwidth]{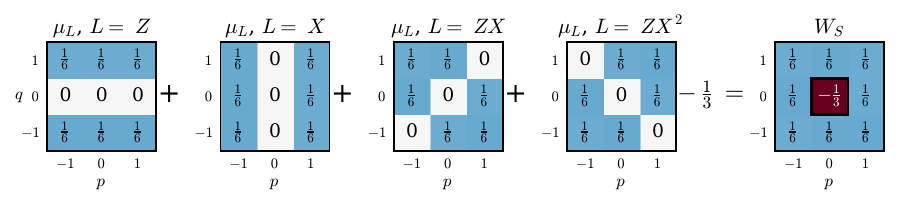}
\caption{The strange state as a non-negative measure on a four-sheeted cover of the phase space $\Z_3^2$, one sheet per context. As in Figure~\ref{fig:strangeintro}, the momentum $p$ is on the horizontal axis, the position $q$ is on the vertical axis and the origin is in the centre. Each sheet is a probability distribution. The Wigner function is the sum of the sheets minus the uniform background $\frac13$.}
\label{fig:sheets}
\end{figure}

Figure~\ref{fig:sheets} shows the four sheets of the strange state. The sheet of a line $L$ is $0$ on $L$ and $\frac16$ at the six other points. All four sheets vanish at the origin, so~\eqref{eq:sheets} gives $W_S(0)=-\frac13$. Every other point lies on exactly one of the four lines, so three sheets have weight $\frac16$ there, and the Wigner function is $\frac36-\frac13=\frac16$.

We say that the sheets can be \emph{merged} if one probability distribution on $V$ gives every context $L$ the same outcome distribution as the sheet of $L$. By Corollary~\ref{cor:unique} this happens exactly when $W_\rho\ge0$. Merging is gluing in the language of covers, and the sheets of a Wigner-negative state cannot be merged without negative mass.

Table~\ref{tab:dictionary} collects the correspondence between physics and sheaves. A \emph{section} of a presheaf $G$ over $K$ is an element of $G(K)$.

\begin{table}[t]
\centering
\begin{tabular}{@{}ll@{}}
\toprule
Physics & Site and sheaves\\
\midrule
Outcome space of a context $I$ & $D(I)\cong V/I\perpc$\\
Phase space ($n\ge2$) & $\varprojlim_I D(I)$\\
Outcome distribution of a context & Section of $P=Q$ over $I$\\
Compatible family of context distributions & Section of the sheaf $E$ over $V$\\
Quantum state / classical state & Section of $Q$ / of $P$ over $V$\\
Wigner function & Unique gluing in the sheaf $F$\\
Reduced state, coarse-grained statistics & Restriction to a subspace $K$\\
Negativity & $\chi_\rho\in E(V)$ not in the image of $P(V)$\\
\bottomrule
\end{tabular}
\caption{Dictionary between physics and sheaves.}
\label{tab:dictionary}
\end{table}

% =====================================================================
\section{The moduli space of empirical models}\label{sec:moduli}

\subsection{A polytope with a simplex and a convex body inside}

\begin{figure}[t]
\centering
\includegraphics[width=0.5\textwidth]{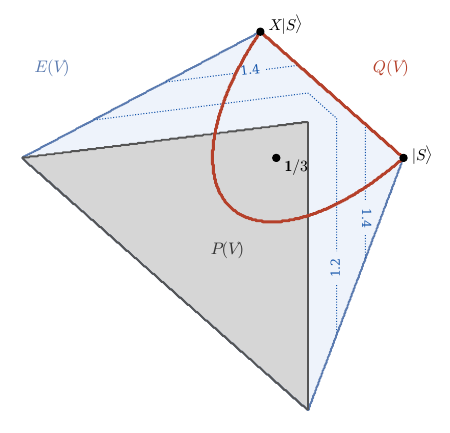}
\caption{A slice of the one-qutrit moduli space through the maximally mixed state, containing two strange states $\ket S$ and $X\ket S$. The quadrilateral is $E(V)$, the grey triangle is the classical simplex $P(V)$, and the red curve bounds the quantum states $Q(V)$. Dotted lines are level sets of the norm $N=\norm{W}_1$ at $1.2$ and $1.4$, and the strange states reach $N=\frac53$. The Wigner-negative states are the quantum states outside the grey triangle.}
\label{fig:moduli}
\end{figure}

The global sections $E(V)$ parametrise all assignments of statistics to the contexts that are consistent on overlaps. We call $E(V)$ the \emph{moduli space of empirical models}. Through the Wigner function, $F(V)$ is the affine space of real functions on $V$ with total $1$, of dimension $d^{2n}-1$, and inside it:
\begin{itemize}
\item $E(V)$ is a polytope, cut out by the linear inequalities $p(L,\lambda)\ge0$ for the $d^n$ outcomes of each Lagrangian $L$;
\item $P(V)\subseteq E(V)$ is the simplex of probability distributions on $V$, whose vertices are the $d^{2n}$ phase points;
\item $Q(V)\subseteq E(V)$ is the convex body of quantum states, which is not a polytope, since its extreme points, the pure states, form a continuum;
\item $P(V)\cap Q(V)$ is the set of states with non-negative Wigner function.
\end{itemize}
So the Wigner-negative states are the points of $Q(V)$ outside the simplex. Figure~\ref{fig:moduli} shows a slice for one qutrit.

For $n=1$, $E(V)$ is the product of the $d+1$ simplices of the line distributions. A vertex of the product gives one certain outcome to each line, so the vertices are the value assignments. For $d=3$ there are $3^4=81$ of them, and $9$ are phase points.

The polytope $E(V)$ is known in another form. Each point $\chi$ of $E(V)$ is the characteristic function of a Hermitian operator $A$ of trace one, and the number $p(L,\lambda)$ is $\Tr(A\,\Pi(L,\lambda))$. The projectors $\Pi(L,\lambda)$ onto the outcomes of the maximal contexts are the pure stabilizer states, so $E(V)$ consists of the Hermitian operators of trace one that have non-negative overlap with every stabilizer state. This is the $\Lambda$ polytope, which Zurel, Okay and Raussendorf~\cite{ZOR} introduced for qubits and which~\cite{ZORH} extends to qudits of any dimension. Every quantum state lies in the polytope, so it is a probabilistic mixture of the vertices. The vertices are the hidden variables of a model of quantum computation with magic states, and for odd $d$ the phase points are among the vertices~\cite[Theorem~3]{ZORH}. We use in addition that $E(V)$ is the set of global sections of a sheaf, with projections $E(V)\to E(K)$ that keep only the statistics of the contexts inside a subspace $K$.

\subsection{Mana as a base norm}

How far is a state from being classical? We measure the negative weight that we need to write the state in terms of classical states. Let $B$ be a compact convex set in an affine hyperplane that does not contain the origin, with non-empty interior relative to the hyperplane. The set $B$ defines a \emph{base norm} on the vector space~\cite{Plavala}, which we evaluate on the hyperplane,
\begin{equation}
\norm{x}_B=\min\{a+b:\ x=a\,y-b\,z,\ y,z\in B,\ a,b\ge0\}.
\end{equation}
We write $x$ as a multiple of one point of $B$ minus a multiple of another, and the norm is the least total weight. On the hyperplane $a-b=1$, so the norm is at least $1$, and it equals $1$ exactly on $B$. The hyperplane $F(V)$ of functions with total $1$ contains the simplex $P(V)$, which is the base of the cone of non-negative functions on $V$.

\begin{proposition}\label{prop:basenorm}
For the simplex $B=P(V)$ and $\chi\in F(V)$ with Wigner function $w$:
\begin{enumerate}[label=(\alph*)]
\item $\norm{\chi}_{P(V)}=\norm{w}_1$. For a state we write $N(\rho)=\norm{W_\rho}_1$, so mana~\cite{Veitch} is $M(\rho)=\log N(\rho)$.
\item $\norm{\chi}_{P(V)}=1+2t$, where $t$ is the least number with $\chi=(1+t)\,y-t\,z$ for points $y,z$ of the simplex. So the state lies on a line through the classical states $y$ and $z$, at a distance beyond $y$ of $t$ times the distance from $z$ to $y$.
\item The norm is invariant under every affine map of $F(V)$ that preserves the simplex, that is, under every permutation of phase space; in particular under Clifford unitaries.
\item For the quantum body $B=Q(V)$ the base norm is the trace norm, and it equals $1$ on $Q(V)$.
\end{enumerate}
\end{proposition}

\begin{proof}
For (a) and (b), note that $a-b=1$ and put $b=t$, so that $a+b=1+2t$. If $w=(1+t)\,y-t\,z$, then $-w(r)\le t\,z(r)$ at every point $r$, and the sum over the points with $w(r)<0$ gives $\sum_rw_-(r)\le t$, where $w=w_+-w_-$ is the Jordan decomposition. Equality holds for $(1+t)\,y=w_+$ and $t\,z=w_-$. So the norm is $1+2\sum_rw_-(r)=\norm{w}_1$.

(c) Such a map permutes the vertices of the simplex and therefore preserves the least $t$. A Clifford unitary permutes the phase points, by the Clifford covariance of the Wigner function.

(d) The argument of (a) applies to the cone of positive operators, with the positive and negative parts of a Hermitian operator in place of $w_+$ and $w_-$.
\end{proof}

For the strange state, $N(\ket S)=\frac13+\frac86=\frac53$ and $t=\frac13$. The decomposition in (b) is $W_S=\frac43\,y-\frac13\,z$, where $y$ is the uniform distribution on the eight points and $z$ is the point mass at the origin.

So the moduli space carries two norms, one for the classical simplex and one for the quantum body. The quantum norm is $1$ on every quantum state, whereas the classical norm is $1$ exactly on the classical states, and on a Wigner-negative state it measures how far beyond the simplex the state lies. In Figure~\ref{fig:moduli} the dotted polygons are the level sets of the classical norm, nested around the simplex.

For one qutrit the maximum of the norm over $E(V)$ is $\frac73$, a value that all $72$ value assignments outside the set of phase points attain. Their Wigner functions are $-\frac13$ at two phase points, so $t=\frac23$. The maximum over $Q(V)$ is only $\frac53$, attained at the strange states and the Norrell states~\cite{Veitch,JP}.

Base norms are a standard way to quantify a resource~\cite{Regula}. With the polytope of stabilizer states in place of $P(V)$, the same construction gives the robustness of magic~\cite{HC}. For general families of context distributions, the least $L^1$ norm of a signed global distribution has been used as a measure of contextuality~\cite{dBKO}, and the contextual fraction~\cite{ABM} is a related measure. The negative values of the Wigner function of a reduced state bound the contextual fraction of the whole state from below~\cite{SIOG}. Here we use the family of these norms over all subspaces.

\subsection{Projections: the profile}\label{sec:profile}

The norm $N(\rho)$ is a single number. To locate the negativity in phase space, we evaluate the norm on every subspace. Each subspace $K$ has its own moduli space $E(K)$, with its own simplex $P(K)$ of probability distributions on $V/K\perpc$. The restriction map $\pi_K\colon E(V)\to E(K)$ is a linear projection, namely marginalisation along $V\to V/K\perpc$, and it sends the simplex $P(V)$ onto the simplex $P(K)$.

\begin{definition}\label{def:profile}
The \emph{profile} of $\chi\in E(V)$ is $\nu_\chi(K)=\norm{\pi_K\chi}_{P(K)}$, the base norm of its projection, for $K\in\Sub(V)$. For a state we write $\nu_\rho$.
\end{definition}

By Proposition~\ref{prop:basenorm}(a), $\nu_\chi(K)$ is the sum of the absolute values of the $K$-transform of $\chi$. For the strange state of one qutrit, $\nu$ is $1$ on $0$ and on the four lines, and $\frac53$ on $V$.

\begin{proposition}\label{prop:profile}
\begin{enumerate}[label=(\alph*)]
\item $\nu_\chi(K)\ge1$, with equality exactly when $\pi_K\chi\in P(K)$, that is, when $\chi$ is classical on $K$.
\item $\nu_\chi(I)=1$ for every context $I$, and $\nu_\chi(V)=\norm{W}_1$.
\item $\nu_\chi$ is monotone, that is, $K'\subseteq K$ implies $\nu_\chi(K')\le\nu_\chi(K)$.
\item For states of two systems, $\nu_{\rho\otimes\sigma}(K_1\oplus K_2)=\nu_\rho(K_1)\,\nu_\sigma(K_2)$.
\end{enumerate}
\end{proposition}

\begin{proof}
(a) By Proposition~\ref{prop:basenorm}(a) on $K$, $\nu_\chi(K)$ is the $L^1$ norm of a function with total $1$, so it is at least $1$, with equality exactly when the function is non-negative. (b) For a context this is the definition of $E$, and for $K=V$ it is Proposition~\ref{prop:basenorm}(a). (c) Let $w$ be the $K$-transform of $\chi$, and write $w=(1+t)\,y-t\,z$ with the least $t$. Marginalisation along $V/K\perpc\to V/K'^{\perp}$ is linear and preserves probability distributions, so the $K'$-transform has a decomposition of the same form with the same $t$. (d) The transform of a product is the product of the transforms, and $L^1$ norms multiply.
\end{proof}

\begin{figure}[t]
\centering
\includegraphics[width=0.92\textwidth]{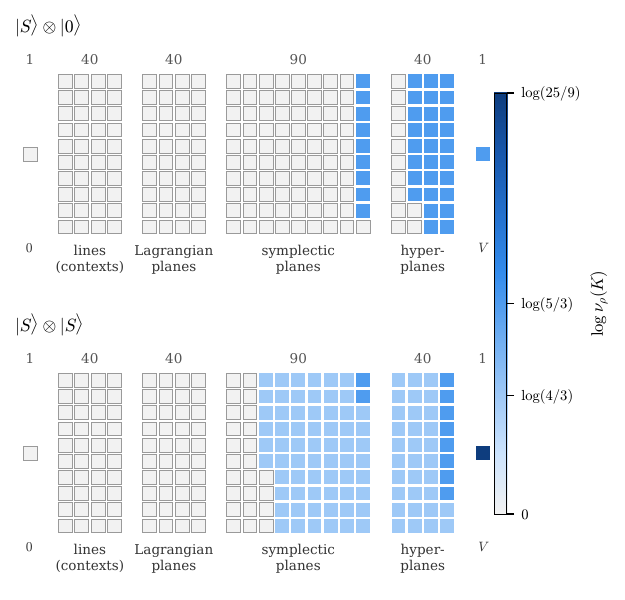}
\caption{How far two states of two qutrits are from being classical on each of the $212$ subspaces $K$ of their phase space $\Z_3^4$. Each cell is a subspace, grouped by type, with the number of each type above the group. The colour is $\log\nu_\rho(K)$. Grey cells are subspaces on which the state is classical. Top: a strange state with a stabilizer ancilla. Bottom: two strange states.}
\label{fig:landscape}
\end{figure}

Where does the negativity of a state sit? Figure~\ref{fig:landscape} shows $\log\nu_\rho$ for two states of two qutrits, $\ket S\otimes\ket0$ and $\ket S\otimes\ket S$, on all $212$ subspaces of $V=\Z_3^4$. By Proposition~\ref{prop:profile}(b), the cell of every line and of every Lagrangian plane is grey, since these subspaces are contexts. The cell of $V$, on the right, has the value $\log\norm{W_\rho}_1$, which is the mana. By part (d) the mana is $\log\frac53$ for the first state and $2\log\frac53$ for the second. By part (c), a subspace is never lighter than a subspace that it contains, since a larger part of a state can only reveal more negativity.

The cells in between locate the negativity. Each symplectic plane is the phase space of one qutrit in some Clifford frame. Two orthogonal symplectic planes are the phase spaces of two different qutrits. For $\ket S\otimes\ket0$ only $9$ of the $90$ symplectic planes are coloured. These nine planes are the phase space $V_A$ of the first qutrit and eight tilted copies. In a tilted copy we add to each vector of $V_A$ a multiple of the $Z$ vector of the ancilla, and the multiple depends linearly on the vector. The outcome of $Z$ on $\ket0$ is certain, so the statistics on a tilted copy are again those of the strange state. No two of the nine planes are orthogonal, so the negativity sits in one place. For $\ket S\otimes\ket S$, $66$ planes are coloured, including the two orthogonal factor planes, so the negativity sits in two independent places.

The profile is a function on the objects of the site that is monotone along the arrows. In Lawvere's logic of distances~\cite{Lawvere} a truth value is a number in $[0,\infty]$, where $0$ means true and larger numbers mean further from true. If we interpret $\log\nu_\rho(K)$ as a degree of falsity of the statement that $\rho$ is classical on $K$, then the profile is a truth value in this logic. The statement is true on every context and false to the degree $M(\rho)$ on $V$.

\subsection{The classical sieve and the stratification}

We now forget the amounts and keep only the grey cells of Figure~\ref{fig:landscape}, the subspaces on which the state is classical. If a model is classical on $K$, then it is classical on every subspace of $K$. So these subspaces form a \emph{sieve} on $V$, which, as in Section~\ref{sec:coverstep}, is a set of subspaces that contains all subspaces of its members. The sieve is \emph{covering} if it contains every context. In a category of presheaves, sieves play the role of truth values, and the \emph{characteristic map} of the subpresheaf $P\subseteq E$ sends a model to its sieve.

\begin{proposition}\label{prop:sieve}
For $\chi\in E(V)$, let $C_\chi=\{K\in\Sub(V):\nu_\chi(K)=1\}$, the set of subspaces on which $\chi$ is classical.
\begin{enumerate}[label=(\alph*)]
\item $C_\chi$ is a covering sieve of $V$. It is the value at $\chi$ of the characteristic map of the subpresheaf $P\subseteq E$, and it is the maximal sieve exactly when $\chi\in P(V)$.
\item For each covering sieve $S$, the set $E_{\supseteq S}=\{\chi\in E(V):C_\chi\supseteq S\}=\bigcap_{K\in S}\pi_K^{-1}P(K)$ is a polytope. These polytopes decrease as $S$ grows, from $E_{\supseteq\Iso(V)}=E(V)$ to $E_{\supseteq\Sub(V)}=P(V)$.
\end{enumerate}
\end{proposition}

\begin{proof}
(a) $C_\chi$ is a sieve by Proposition~\ref{prop:profile}(c) and contains every context by (b), so it is covering. In a category of presheaves the characteristic map of a subpresheaf $P\subseteq E$ sends a section $\chi$ over $V$ to the sieve of those $K$ with $\res{\chi}{K}\in P(K)$, which is $C_\chi$ by Proposition~\ref{prop:profile}(a). The sieve is maximal exactly when it contains $V$, that is, when $\chi\in P(V)$. (b) Each $\pi_K^{-1}P(K)$ is the preimage of a simplex under a linear map, intersected with the polytope $E(V)$, and a finite intersection of polytopes is a polytope. A larger $S$ imposes more conditions. For $S=\Iso(V)$ they hold on all of $E(V)$, and for $S=\Sub(V)$ they include $\chi\in P(V)$.
\end{proof}

In other words, the square of presheaves
\[
\begin{tikzcd}
P \arrow[r] \arrow[d,hook] & 1 \arrow[d,"\mathrm{true}"]\\
E \arrow[r,"C"] & \Omega
\end{tikzcd}
\]
is a pullback. Here $1$ is the presheaf with one element over each subspace, and $\Omega(K)$ is the set of sieves on $K$. The map $\mathrm{true}$ picks out the maximal sieve, and $C$ sends $\chi\in E(K)$ to the sieve of subspaces of $K$ on which $\chi$ is classical.

Since the characteristic map of $P$ takes values in covering sieves, $P$ is dense in $E$ for the topology $J$. This means that every element of $E(K)$ lies in $P$ after restriction to the pieces of a cover of $K$, here the contexts. Since $E$ is a sheaf, this is another way of saying that $E$ is the sheafification of $P$.

The non-empty sets among $E_S=\{\chi:C_\chi=S\}$ partition the moduli space into finitely many strata. The stratum $E_S$ consists of the points of the polytope $E_{\supseteq S}$ that lie in no $E_{\supseteq S'}$ with $S'\supsetneq S$. The classical simplex is the stratum of the maximal sieve. The stratum of the minimal covering sieve $\Iso(V)$ consists of the empirical models that are non-classical on every subspace that is not a context.

For one qudit, $\Sub(V)$ consists of $0$, the $d+1$ lines and $V$, so there are only two covering sieves and two strata, one for the classical models and one for all others. The strange state and the Norrell state, for example, lie in the same stratum.

The stratification has more content from two qudits on. For two qutrits the $212$ subspaces consist of $0$, $40$ lines and $40$ Lagrangian planes, which are the contexts, together with $90$ symplectic planes, $40$ hyperplanes and $V$. Beyond the contexts, the two Wigner-negative states of Figure~\ref{fig:landscape} have the following sieves.
\begin{itemize}
\item $\ket S\otimes\ket0$ is classical on $81$ of the symplectic planes and $12$ of the hyperplanes;
\item $\ket S\otimes\ket S$ is classical on $24$ symplectic planes and no hyperplane.
\end{itemize}
The stratum of a state records the combinatorial part of its negativity, and the profile records the amounts.

% =====================================================================
\section{The space of a state, and a geometric characterisation of negativity}\label{sec:space}

The stratum records on which subspaces a state is classical. This record is coarse. For one qudit there are only two strata, so the stratum only says whether a state is Wigner negative. We therefore ask a finer question. Which \emph{sets of contexts} can one probability distribution on phase space explain? The answer is a simplicial complex. The complex turns the cover of Section~\ref{sec:cover} into a geometric object attached to each state, and characterises negativity by holes.

\subsection{The classicality complex}

The elementary contexts are the lines of $V$, its one-dimensional subspaces. A set $A$ of lines is \emph{jointly classical} for $\rho$ if one probability distribution on phase space has the outcome distribution of $\rho$ on every line of $A$. For one qudit the lines are the maximal contexts, and $A$ is jointly classical exactly when the sheets of its lines can be merged.

For several qudits there are also larger contexts, but it suffices to work with lines. Every operator $T_u$ of a context $I$ lies on a line inside $I$, so the statistics of these lines determine $\res{\chi_\rho}{I}$, and with it the joint distribution of $I$. In this section and the next, the contexts of a set $A$ are its lines.

\begin{definition}\label{def:complex}
The \emph{classicality complex} $K_\rho$ is the simplicial complex whose vertices are the lines of $V$ and whose faces are the jointly classical sets of lines. More generally, for $t\ge1$, $K_\rho(t)$ is the complex of sets $A$ with a signed model $w$ of norm $\norm{w}_1\le t$, and $K_\rho=K_\rho(1)$. Here a \emph{signed model} of $A$ is a real function on $V$ with sum $1$ whose marginal on every line of $A$ is the outcome distribution of $\rho$.
\end{definition}

A signed model of $A$ is also a signed model of every subset of $A$, so $K_\rho(t)$ is a simplicial complex. A signed model of norm $1$ has no negative values, so $t=1$ gives the jointly classical sets. As $t$ grows we allow more negative weight. The growing family $K_\rho(t)$ is called a \emph{filtration}, and we think of $t$ as a time at which faces appear. For the strange state, any three of the four contexts form a face from the start, at $t=1$. The only signed model of all four contexts is the Wigner function (Corollary~\ref{cor:unique}), which has norm $\frac53$, so the solid tetrahedron appears at $t=\frac53$.

How does the complex refine the stratum? A subspace $K$ is in the classical sieve $C_\rho$ exactly when the lines inside $K$ form a face of $K_\rho$, because the statistics of those lines determine $\res{\chi_\rho}{K}$. Moreover, $\nu_\rho(K)$ is the least $\norm{w}_1$ of a signed model of the lines inside $K$ (Appendix~\ref{app:proofs}). So the complex determines the stratum.

Whether given marginals have a common extension is the classical marginal problem. Vorob'ev~\cite{Vorobev} characterised the simplicial complexes on which every consistent family of marginals extends. Simplicial complexes also describe which sets of measurements are jointly measurable~\cite{KHF}, and three measurements that are compatible in pairs but not all together form Specker's scenario~\cite{LSW}. There the complex belongs to the measurements, whereas here the complex belongs to the state.

\subsection{Negativity is a hollow simplex}

A \emph{hollow simplex} of $K_\rho$ is a set $\sigma$ of lines that is not a face, although every proper subset of $\sigma$ is a face. In combinatorics such a set is called a minimal non-face. The faces of $K_\rho$ with all vertices in $\sigma$ form the full subcomplex on $\sigma$. This subcomplex is the boundary of a simplex, a sphere of dimension $|\sigma|-2$. A hollow triangle is a circle, and a hollow tetrahedron is a $2$-sphere.

\begin{theorem}[Geometric characterisation]\label{thm:hollow}
For every state $\rho$:
\begin{enumerate}[label=(\alph*)]
\item the lines of any context form a face of $K_\rho$, and so does every pair of lines;
\item $\rho$ is Wigner negative if and only if $K_\rho$ has a hollow simplex, and every hollow simplex has at least three vertices, so the sphere it bounds has dimension at least $1$;
\item the span of a hollow simplex is a subspace on which $\rho$ is not classical;
\item the hollow simplex $\sigma$ is filled in the filtration at the least $t$ for which the statistics of $\sigma$ have a signed model of norm $t$, and $K_\rho(t)$ is the full simplex exactly when $t\ge N(\rho)$. So the mana is the logarithm of the time at which the complex becomes the full simplex.
\end{enumerate}
\end{theorem}

\begin{proof}
(a) A context is classical for every state (Proposition~\ref{prop:profile}(b)), and the statistics of its lines are marginals of its own outcome distribution. So the lines of a context form a face. Two commuting lines lie in a common context, so they also form a face. For two lines that do not commute, $\ell_1+\ell_2$ is a symplectic plane $H$, and $D(H)\cong D(\ell_1)\times D(\ell_2)$, since a functional on $H$ is given by its restrictions to the two lines. The product of the two outcome distributions is a probability distribution on $D(H)$ with the right marginals. Each point of $D(H)$ corresponds to a coset of $H\perpc$ in $V$. We spread the weight of each point uniformly over its coset and obtain a probability distribution on $V$ that explains both lines.

(b) By Appendix~\ref{app:proofs}, applied to $K=V$, the set of all lines is a face exactly when $\nu_\rho(V)=N(\rho)=1$, that is, when $W_\rho\ge0$. So $\rho$ is Wigner negative if and only if $K_\rho$ is not the full simplex. In that case some set of lines is not a face, and a set of least size with this property is a hollow simplex. A full simplex has no hollow simplex. By (a) all sets of one or two lines are faces, so a hollow simplex has at least three vertices.

(c) The set of lines in the span contains the non-face $\sigma$, so it is not a face, and $\rho$ is not classical on the span.

(d) The first statement is the definition of the filtration. The statistics of all lines have exactly one signed model, $W_\rho$ (Corollary~\ref{cor:unique}), so the set of all lines enters at $t=\norm{W_\rho}_1=N(\rho)$.
\end{proof}

So a state is Wigner negative exactly when its complex has a hole, by which we mean a hollow simplex. The complex therefore detects the negativity of the Wigner function.

In the moduli space $E(V)$ of Section~\ref{sec:moduli} we can see the hole as a shadow. Let us project the empirical model of $\rho$ onto the statistics of the contexts in $\sigma$, which means that we forget the statistics of all other contexts. The projection lies outside the image of the classical simplex $P(V)$, while each further projection onto a proper subfamily lies inside.

\subsection{Examples}

\begin{figure}[t]
\centering
\includegraphics[width=\textwidth]{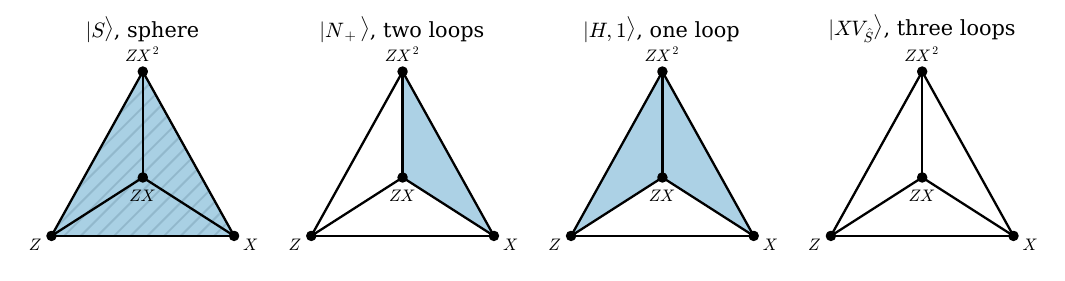}
\caption{The classicality complex of each qutrit Clifford eigenstate, drawn as a subcomplex of the tetrahedron on the four contexts. All six edges are present for every state, and shaded triangles are the jointly classical triples. For $\ket S$ all four triangles are present (the hatched one is the outer face) but the tetrahedron itself is not. So the complex of $\ket S$ is a hollow tetrahedron, a $2$-sphere.}
\label{fig:complex3}
\end{figure}

For one qutrit, phase space $\Z_3^2$ has four lines, the contexts $Z$, $X$, $ZX$ and $ZX^2$, so $K_\rho$ is a subcomplex of the tetrahedron. By Theorem~\ref{thm:hollow}(a) all six edges are present, and only the four triangles and the tetrahedron itself can be missing. As examples we take the four non-degenerate qutrit Clifford eigenstates of~\cite{JP}, up to Clifford unitaries. Each is the eigenvector of a Clifford unitary for a non-degenerate eigenvalue. For
\begin{align}
\ket S&=\tfrac1{\sqrt2}(\ket1-\ket2), & \ket{H,1}&=\cos\theta\ket0+\tfrac{\sin\theta}{\sqrt2}(\ket1+\ket2),\\
\ket{N_+}&=\tfrac1{\sqrt2}(\ket1+\ket2), & \ket{XV_{\hat S}}&=\tfrac1{\sqrt3}(\xi^5\ket0+\xi^4\ket1+\ket2),
\end{align}
with $\theta=\frac12\arctan\sqrt2$ and $\xi=e^{2\pi i/9}$, Figure~\ref{fig:complex3} shows the complexes and Table~\ref{tab:complex3} lists their shapes. The state $\ket{N_+}$ is the Norrell state, and the labels are those of~\cite{JP}.

For one qutrit we can decide by hand whether three contexts are jointly classical. The Wigner function is one signed model of the three contexts, and we look for the others. If two functions on $\Z_3^2$ have the same statistics on three contexts, then the Fourier transform of their difference vanishes on the three lines and lives on the fourth. So the difference is a function $f(\lambda)$ of the outcome $\lambda$ of the fourth context, and its three values have sum zero. Conversely, adding such a function does not change the statistics of the three contexts, because each outcome of these contexts is a line of three points, one for each $\lambda$. The model $W_\rho(r)+f(\lambda)$ is non-negative if $f(\lambda)$ is at least $-W_\rho(r)$ at every point $r$ with outcome $\lambda$. Three such values with sum zero exist if and only if
\begin{equation}\label{eq:triple}
\sum_{\lambda}\ \min_{r\mapsto\lambda}W_\rho(r)\ \ge\ 0,
\end{equation}
where $\lambda$ runs over the outcomes of the fourth context and $r$ over the phase points with outcome $\lambda$. So~\eqref{eq:triple} is the condition for the triple to be jointly classical.

For the strange state the three minima are $-\frac13$, $\frac16$ and $\frac16$, whichever context we leave out, so the sum is $0$ and every triple is jointly classical. For the Norrell state the Wigner function is $\frac13$ at the origin, $-\frac16$ at the other two points on the line of $Z$ through the origin, and $\frac16$ at the remaining six points. If we leave out $Z$, then the minima are $-\frac16$, $\frac16$ and $\frac16$, and the triple $X$, $ZX$, $ZX^2$ is jointly classical. If we leave out any other context, then the minima are $\frac16$, $-\frac16$ and $-\frac16$. Their sum is negative, so the triangle is missing.

\begin{table}[t]
\centering
\small
\begin{tabular}{@{}llll@{}}
\toprule
State & $N(\rho)$ & Space $K_\rho$ & Hollow simplices\\
\midrule
stabilizer & $1$ & tetrahedron (a point) & none\\
$\ket S$ & $\frac53$ & $S^2$ & the tetrahedron\\
$\ket{N_+}$ & $\frac53$ & $S^1\vee S^1$ & three triangles\\
$\ket{H,1}$ & $(1+2\sqrt3)/3$ & $S^1$ & two triangles\\
$\ket{XV_{\hat S}}$ & $(1+4\cos\frac{\pi}{9})/3$ & $S^1\vee S^1\vee S^1$ & four triangles\\
\bottomrule
\end{tabular}
\caption{The spaces of the qutrit Clifford eigenstates, up to continuous deformation. Here $S^1$ is a circle, $S^2$ is a sphere, and $\vee$ joins two spaces at one point.}
\label{tab:complex3}
\end{table}

The strange state hides its negativity best among these states. Only all four contexts together reveal the negativity.

The Norrell state has the same mana, but three contexts already reveal its negativity. Its complex has three hollow triangles and the shape of two circles joined at a point. The complexes of $\ket{H,1}$ and $\ket{XV_{\hat S}}$ have the shape of one circle and of three. So mana does not determine the space.

For two qutrits, phase space $\Z_3^4$ has $40$ lines, and we can no longer draw the complex. We can still list its holes and ask in which subspaces they lie. Whether a given set of lines has a non-negative model is a linear programming problem, and in this way we found the hollow simplices with at most four vertices for three states. Recall that a symplectic plane is the phase space of one qutrit in some Clifford frame, so its four lines behave as in the examples above.
\begin{itemize}
\item $\ket S\otimes\ket0$ has no hollow triangles and exactly $9$ hollow tetrahedra. Each consists of the four lines of a symplectic plane, and these are the $9$ planes coloured in the top panel of Figure~\ref{fig:landscape}. On each of them the reduced state has $N=\frac53$ and the space of the strange state, a $2$-sphere. No two of the nine planes are orthogonal. There are also larger hollow simplices, each of which spans the hyperplane of the first qutrit together with the $Z$ line of the ancilla.
\item $\ket S\otimes\ket S$ has no hollow triangles and $66$ hollow tetrahedra, again one for each coloured plane in the bottom panel of Figure~\ref{fig:landscape}. Two of them lie in the factor planes, the phase spaces of the two qutrits, which are orthogonal.
\item $\ket{N_+}\otimes\ket0$ has $27$ hollow triangles, three in each of $9$ planes, and $54$ hollow tetrahedra that do not lie in any plane. Each of the $54$ spans the same hyperplane, the phase space of the first qutrit together with the $Z$ line of the ancilla. By Appendix~\ref{app:proofs}, every line outside this hyperplane is a cone point of the complex, that is, a vertex that we can add to every face. No hole can involve such a line $\ell$, because the other vertices of a hollow simplex form a face, and adding $\ell$ would give a face again.
\end{itemize}
So the space of a state is a configuration of holes, and each hole is attached to the subspace that its contexts span. The holes also show in how many independent places the negativity sits.

A hollow simplex need not remain a hole in the topology of the whole complex, since other faces can fill the hole. Suppose, for example, that a qutrit state has three of the four triangles. The missing triangle is hollow, but the other three form a disk with the same boundary, so the whole complex can be contracted to a point. Such Wigner-negative states exist (the case $g=3$ of Proposition~\ref{prop:sixspaces}). For this reason Theorem~\ref{thm:hollow} speaks of hollow simplices, that is, of spheres in full subcomplexes, and not of the homology of $K_\rho$.

% =====================================================================
\section{A discrete gradation of the state space}\label{sec:gradation}

How many different spaces are there? Every state with $W_\rho\ge0$ has the same space, the full simplex, in which all sheets merge into one phase space. A Wigner-negative state has a different space. Since the complex of a state is a subcomplex of a fixed finite simplex, there are finitely many spaces, and many states share the same space. The map $\rho\mapsto K_\rho$ therefore cuts the convex body $Q(V)$ of quantum states into finitely many pieces.

We first describe the space of a state by glued sheets, which is all that the main text needs. Appendix~\ref{sec:categorical} gives an equivalent description in the language of topoi, in which the space of a Wigner-negative state is an open and dense part of phase space that is not the whole of phase space.

\subsection{The space of a state: glued sheets}\label{sec:concrete}

We now turn the complex $K_\rho$ into a space made of copies of phase space. A \emph{facet} of a complex is a face that is not contained in a larger face, so a facet $\varphi$ of $K_\rho$ is a maximal jointly classical set of contexts.

\begin{definition}\label{def:space}
The \emph{space $X_\rho$ of a state} $\rho$ has one copy $V_\varphi$ of phase space, called a \emph{sheet}, for each facet $\varphi$ of $K_\rho$. For every context $\ell\in\varphi\cap\varphi'$ we identify each outcome of $\ell$ on $V_\varphi$, that is, each coset of $\ell\perpc$, with the same outcome on $V_{\varphi'}$, and we say that the two sheets are \emph{glued along} $\ell$. Two states have the \emph{same space} if they have the same complex $K_\rho$.
\end{definition}

Each sheet $V_\varphi$ carries a probability distribution $\mu_\varphi$ with the statistics of every context in $\varphi$. If two facets $\varphi$ and $\varphi'$ share contexts, then $\mu_\varphi$ and $\mu_{\varphi'}$ have the same marginals on the shared contexts, so the distributions respect the gluing. The distributions $\mu_\varphi$ are in general not unique, and we regard them as additional data on the space.

If $\rho$ is classical, then $K_\rho$ has a single facet, the set of all lines, and $X_\rho$ is one sheet, the phase space $V$ with the distribution $W_\rho$. If $\rho$ is Wigner negative, then $X_\rho$ has at least two sheets, and no single sheet carries all the statistics. The strange state has four sheets, one for each triangle. The Norrell state also has four sheets. One of them explains $X$, $ZX$ and $ZX^2$, and each of the other three explains $Z$ together with one of these contexts.

This gluing is a statement about statistics and does not identify points of different sheets. What is the shape of the space? To record how the sheets overlap, we take one vertex for each sheet and one simplex for each set of sheets with a common context. For the strange state, any three sheets have exactly one context in common and all four have none, so we obtain a hollow tetrahedron again. In general, every non-empty intersection of facets is a face, hence contractible. By the nerve theorem the resulting complex then has the homotopy type of $K_\rho$, that is, the same shape up to continuous deformation. The shape is a $2$-sphere for the strange state, two circles joined at a point for the Norrell state, and a point for a classical state. For one qudit, Section~\ref{sec:surface} starts from one sheet for each context and identifies points as well, which gives a surface.

Note that the cover of Section~\ref{sec:cover} has one sheet for each maximal context, for every state. The space $X_\rho$ arises when we merge those sheets as far as the state allows. For several qudits one can also use the maximal contexts, in place of the lines, as the vertices of the complex. A set of maximal contexts is jointly classical exactly when the set of all lines contained in them is a face of $K_\rho$, so $K_\rho$ determines the resulting complex, and for one qudit the two complexes coincide.

\subsection{The gradation}\label{sec:gradationsub}

We now ask how the pieces of the state space fit together. For a simplicial complex $\mathcal K$ on the lines of $V$, let $Q_{\mathcal K}=\{\rho\in Q(V):K_\rho=\mathcal K\}$ be the set of states with complex $\mathcal K$. A Clifford unitary maps each $T_u$ to a multiple of $T_{gu}$ for a linear symplectic map $g$, its \emph{symplectic part}. The map $g$ permutes the lines of $V$, and we write $g\mathcal K$ for the image of $\mathcal K$.

\begin{proposition}\label{prop:gradation}
\begin{enumerate}[label=(\alph*)]
\item $Q(V)$ is the disjoint union of the finitely many non-empty $Q_{\mathcal K}$, and a Clifford unitary with symplectic part $g$ maps $Q_{\mathcal K}$ onto $Q_{g\mathcal K}$.
\item For every $\mathcal K$, the set $Q_{\ge\mathcal K}=\{\rho:K_\rho\supseteq\mathcal K\}$ is compact and convex, namely the intersection of $Q(V)$ with a polytope. In particular $K_{p\rho+(1-p)\sigma}\supseteq K_\rho\cap K_\sigma$.
\item For the full simplex $\mathcal K$, $Q_{\mathcal K}$ is the set of states with non-negative Wigner function. Mixing with a classical state does not remove faces. Along $(1-p)\rho+p\,\mathbf1/d^n$ the complex only gains faces, and it becomes the full simplex at the value of $p$ where the Wigner function becomes non-negative.
\end{enumerate}
\end{proposition}

\begin{proof}
(a) $K_\rho$ contains all pairs of lines (Theorem~\ref{thm:hollow}), so it is one of finitely many complexes. A Clifford unitary permutes the lines and also the phase points, so it carries probability distributions on $V$ to probability distributions and preserves joint classicality.

(b) A set $A$ of lines is a face of $K_\rho$ when some probability distribution $w$ on $V$ has the statistics of $\rho$ on $A$. The statistics on $A$ depend linearly on $w$, so the statistics that some $w$ reproduces form the image of the simplex $P(V)$ under a linear map, which is a polytope. The preimage of this polytope in $E(V)$ is again a polytope, and $Q_{\ge\mathcal K}$ is the intersection of $Q(V)$ with these preimages for all faces $A$ of $\mathcal K$. For the last statement, let $A$ be a face of both $K_\rho$ and $K_\sigma$. Mixing the two probability distributions gives a distribution that explains $A$ for the mixture.

(c) The first statement is Theorem~\ref{thm:hollow}(b). A classical state $\sigma$ has the full simplex as its complex, so $K_\rho\cap K_\sigma=K_\rho$, and the second statement follows from (b). We call the mixture of $\rho$ with $\mathbf1/d^n$ in (c) \emph{depolarising noise}. A state with more depolarising noise is a mixture of a state with less noise and the classical state $\mathbf1/d^n$, so the complex only gains faces. The last claim is again the first statement.
\end{proof}

So each piece $Q_{\mathcal K}$ is the compact convex set $Q_{\ge\mathcal K}$ with finitely many compact convex subsets $Q_{\ge\mathcal K'}$ removed, where $\mathcal K'\supsetneq\mathcal K$. Inclusion of complexes orders the pieces, with the classical states at the top, and depolarising noise cannot move a state down in this order.

\subsection{One qutrit: six spaces}

For one qutrit we can list all pieces.

\begin{proposition}\label{prop:sixspaces}
Up to Clifford unitaries, the space of a qutrit state is one of six, determined by the number $g\in\{0,\dots,5\}$ of its faces of dimension at least $2$:
\begin{center}\small
\begin{tabular}{@{}lcccccc@{}}
\toprule
$g$ & $0$ & $1$ & $2$ & $3$ & $4$ & $5$\\
$K_\rho$ & no triangles & one triangle & two triangles & three triangles & four triangles & tetrahedron\\
shape & $S^1\vee S^1\vee S^1$ & $S^1\vee S^1$ & $S^1$ & disk & $S^2$ & point\\
\bottomrule
\end{tabular}
\end{center}
All six occur. The state is classical exactly when $g=5$.
\end{proposition}

\begin{proof}
All six edges are present by Theorem~\ref{thm:hollow}(a), and the tetrahedron is a face only if all four triangles are. The Clifford group acts on the four lines of $\Z_3^2$ through $\mathrm{PSL}(2,3)\cong A_4$, which is transitive on the subsets of each size. Each triangle corresponds to the one context that it leaves out, so the number of triangles determines the set of triangles up to symmetry.

For the shapes, we start from the six edges alone. If we shrink the three edges at one vertex to a point, then the other three edges become three circles joined at a point. Each of the first three triangles fills one of the holes of this graph, which leaves two circles, one circle and a disk. The fourth triangle closes the disk to a sphere, and the solid tetrahedron fills the sphere.

It remains to give a state for each value of $g$. By~\eqref{eq:triple}, examples are a stabilizer state ($g=5$), $\ket S$ ($g=4$), the depolarised state $(1-p)\proj{XV_{\hat S}}+p\,\mathbf1/3$ with $p=\frac14$ ($g=3$), $\ket{H,1}$ ($g=2$), $\ket{N_+}$ ($g=1$) and $\ket{XV_{\hat S}}$ ($g=0$).
\end{proof}

\begin{figure}[t]
\centering
\includegraphics[width=0.7\textwidth]{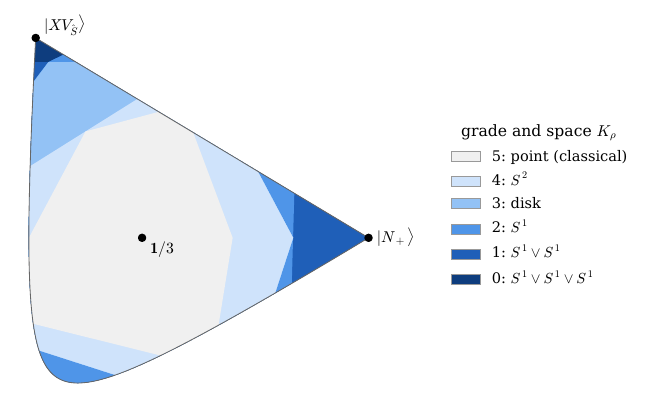}
\caption{The gradation of the one-qutrit state space, on the slice through $\mathbf1/3$ containing $\ket{N_+}$ and $\ket{XV_{\hat S}}$. Each region is the set of states with a given space $K_\rho$. The classical states, all with the same space, form the central region. The space becomes more complicated towards the pure states. The two marked pure states have spaces of grades $1$ and $0$.}
\label{fig:gradation}
\end{figure}

So up to Clifford unitaries the space of a one-qutrit state is given by its grade, an integer from $0$ to $5$ that counts how many of the five higher faces of the tetrahedron are present. Figure~\ref{fig:gradation} shows the grades on a slice of the state space.

The stabilizer states are the only pure states of grade $5$, by Hudson's theorem~\cite{Gross}, and the strange state has grade $4$. Depolarising noise fills the holes, and a state can skip grades on the way. For example, the Norrell state passes from grade $1$ to grade $4$ and then to grade $5$. In the state $(1-p)\proj{N_+}+p\,\mathbf1/3$ each value of the Wigner function is multiplied by $1-p$ and increased by $\frac p9$. For the three hollow triangles the sum in~\eqref{eq:triple} is therefore $-\frac{1-p}6+\frac p3$, so all three are filled at the same moment, at $p=\frac13$. The hollow tetrahedron remains until the smallest value of the Wigner function, $-\frac{1-p}6+\frac p9$, reaches zero at $p=\frac35$.

For two qutrits the gradation is much finer, and we do not know how many pieces there are up to Clifford unitaries.

% =====================================================================
\section{One qudit: a torus with crosscaps}\label{sec:surface}

So far a gluing connects whole sheets and leaves their points apart. Can we also glue the sheets point by point? For one qudit we can, and the result is a closed surface that carries a lattice. For a state with non-negative Wigner function the surface is the torus, and for a Wigner-negative state the surface is non-orientable.

The contexts of one qudit are the $d+1$ lines $\ell$ through the origin of $\Zd^2$, and the outcomes of $\ell$ are the $d$ translates of $\ell$. In this section there is one sheet for each context, that is, one copy of phase space, so a qutrit has four sheets. On the sheet of $\ell$ we choose a probability distribution $w_\ell$ on $\Zd^2$ that gives each translate of $\ell$ the probability of the corresponding outcome. Such a distribution always exists, since we can spread each probability uniformly over its translate as in Section~\ref{sec:cover}, and in general there are many choices. If $W_\rho\ge0$, then we can take $w_\ell=W_\rho$ for all contexts. Otherwise the distributions $w_\ell$ cannot all be equal, since a common distribution would explain all contexts, contrary to Corollary~\ref{cor:unique}.

Let $B$ be a set of phase points that contains every point where the distributions differ. Outside $B$ the sheets carry the same weights, so we identify the corresponding points of all sheets. Over a point of $B$ we keep one point for each context, and each of these points can carry its own weight. The approach called Contextuality-by-Default~\cite{DKC} also uses a separate variable for each context. There the variables are observables, whereas here the variables are phase points, and we separate as few phase points as possible.

The identified points and the separated points lie together on a surface, which we now construct. We start from the torus $T=\R^2/(d\Z)^2$, whose lattice points are $\Zd^2$. Every context $\ell$ is spanned by the class of a primitive integer vector $v_\ell$, that is, a vector whose two coordinates have no common factor, and we fix one such vector for each context. For a qutrit we can take $(1,0)$, $(0,1)$, $(1,1)$ and $(1,-1)$ for the contexts $Z$, $X$, $ZX$ and $ZX^2$. The $d$ points of a translate $r+\ell$ are then exactly the lattice points on the closed straight curve through $r$ in the direction $v_\ell$. Curves of different contexts that meet at a lattice point have different directions there, and we use the directions to separate the curves.

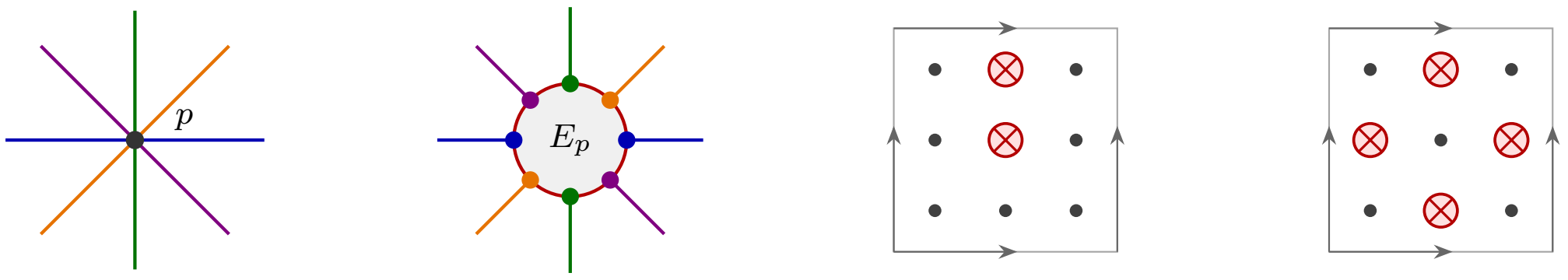
\begin{figure}[t]
\centering
\begin{tikzpicture}[x=1cm,y=1cm,
  pt/.style={circle,fill=black!75,inner sep=1.1pt},
  xcap/.style={circle,draw=red!70!black,fill=red!12,line width=0.7pt,minimum size=8pt,inner sep=0pt,path picture={\draw[red!70!black,line width=0.6pt] (path picture bounding box.south west)--(path picture bounding box.north east) (path picture bounding box.north west)--(path picture bounding box.south east);}},
  tag/.style={font=\footnotesize,align=center,text width=3.6cm}]
\begin{scope}[shift={(0,0)}]
  \draw[blue!70!black,thick] (-1.1,0)--(1.1,0); \draw[green!45!black,thick] (0,-1.1)--(0,1.1); \draw[orange!90!black,thick] (-0.8,-0.8)--(0.8,0.8); \draw[violet,thick] (-0.8,0.8)--(0.8,-0.8);
  \fill[black!80] (0,0) circle (2.2pt); \node[font=\scriptsize] at (0.42,0.17) {$p$};
  \node[tag] at (0,-1.75) {(a) a point of the torus:\\ all contexts meet};
\end{scope}
\begin{scope}[shift={(3.7,0)}]
  \filldraw[fill=black!6,draw=red!70!black,line width=0.8pt] (0,0) circle (0.48);
  \foreach \a/\c in {0/{blue!70!black},45/{orange!90!black},90/{green!45!black},135/{violet}} {
    \draw[\c,thick] (\a:0.48)--(\a:1.13); \draw[\c,thick] (\a+180:0.48)--(\a+180:1.13);
    \fill[\c] (\a:0.48) circle (2.1pt); \fill[\c] (\a+180:0.48) circle (2.1pt);}
  \node[font=\scriptsize] at (0,0) {$E_p$};
  \node[tag] at (0,-1.75) {(b) a crosscap: one point\\ for each context};
\end{scope}
\newcommand{\grid}{\draw[black!35] (-0.95,-0.95) rectangle (0.95,0.95);
  \draw[black!60,-{Stealth[length=1.6mm]}] (-0.95,-0.95)--(0.1,-0.95); \draw[black!60,-{Stealth[length=1.6mm]}] (-0.95,0.95)--(0.1,0.95);
  \draw[black!60,-{Stealth[length=1.6mm]}] (-0.95,-0.95)--(-0.95,0.12); \draw[black!60,-{Stealth[length=1.6mm]}] (0.95,-0.95)--(0.95,0.12);
  \foreach \i in {-1,0,1} \foreach \j in {-1,0,1} {\node[pt] at (0.6*\i,0.6*\j) {};}}
\begin{scope}[shift={(7.4,0)}]\grid \node[xcap] at (0,0) {}; \node[xcap] at (0,0.6) {};
  \node[tag] at (0,-1.75) {(c) Norrell state:\\ two crosscaps};\end{scope}
\begin{scope}[shift={(11.1,0)}]\grid \node[xcap] at (0.6,0) {}; \node[xcap] at (-0.6,0) {}; \node[xcap] at (0,0.6) {}; \node[xcap] at (0,-0.6) {};
  \node[tag] at (0,-1.75) {(d) strange state:\\ four crosscaps};\end{scope}
\end{tikzpicture}
\caption{The surface of a one-qutrit state. (a) At a lattice point of the torus the curves of the four contexts meet. (b) A crosscap replaces the point by a circle whose opposite points are identified, so each context passes through its own point. (c), (d) The nine lattice points on the torus, drawn as a square with opposite sides identified. The origin is in the centre. Crossed circles mark a smallest set of points that have to be replaced by crosscaps. The Norrell state and the strange state have equal mana, but their surfaces differ.}
\label{fig:surface}
\end{figure}

The \emph{real blow-up} of a surface at a point $p$ replaces $p$ by the circle $E_p$ of all directions at $p$, where a direction and its opposite count as the same. A curve through $p$ lifts to a curve that crosses $E_p$ at the point given by its direction. Hence the curves of two contexts that met at $p$ no longer meet there (Figure~\ref{fig:surface}). In topological terms, one cuts out a disk around $p$ and glues in a M\"obius band, whose central circle is $E_p$. This operation is also called attaching a \emph{crosscap}.

Let $T_B$ be the blow-up of $T$ at all points of $B$. This surface is a torus with $|B|$ crosscaps. For $B\neq\emptyset$ it contains a M\"obius band, so it is non-orientable. Its Euler characteristic is $-|B|$, since the torus has Euler characteristic $0$ and each crosscap lowers the value by $1$. Its lattice $\Lambda_B$ consists of the points of $\Zd^2$ outside $B$ and of the points $(p,\ell)$ for $p\in B$, where $(p,\ell)$ is the point of $E_p$ in the direction $v_\ell$. So each point of $B$ is replaced by $d+1$ lattice points, one for each context, which makes four points for a qutrit. Every lifted curve of a context still contains $d$ lattice points, because the lifted curve of $\ell$ passes through $(p,\ell)$ in place of $p$.

\begin{definition}\label{def:surface}
A state $\rho$ of one qudit \emph{lives on} $T_B$ if there is a function $w\ge0$ on $\Lambda_B$ whose sum over the lattice points of each lifted curve is the probability of the corresponding outcome. The \emph{crosscap number} $b(\rho)$ is the least number of points in a set $B$ for which $\rho$ lives on $T_B$. The \emph{surface of $\rho$} is the torus with $b(\rho)$ crosscaps.
\end{definition}

We count only the crosscaps that we add to the torus. A torus with $b\ge1$ crosscaps is also a sphere with $b+2$ crosscaps, so the usual crosscap number of the surface is $b(\rho)+2$ for a Wigner-negative state.

For each context $\ell$, the weights $w$ at the points outside $B$ and at the points $(p,\ell)$ form the probability distribution $w_\ell$ above. So every context sees one ordinary probability distribution on a copy of phase space, and different contexts may disagree only on the crosscaps. If $B$ is empty, then $T_B$ is the torus. If $B$ contains every phase point, then $\Lambda_B$ is the disjoint union of the $d+1$ sheets, and every state lives on $T_B$. The surface of $\rho$ is therefore the most economical choice between these two extremes. Its topological type is determined by $\rho$, while the set $B$ is in general not unique.

For example, let $\rho$ be the strange state, and let $B$ consist of the four points $(1,0)$, $(2,0)$, $(0,1)$ and $(0,2)$, the crossed circles in Figure~\ref{fig:surface}(d). The first coordinate is the momentum and the second the position, so the outcomes of $Z$ are the three rows of the lattice. In the context $Z$ we put weight $\frac12$ at each of $(0,1)$ and $(0,2)$. In each of the other three contexts we put weight $\frac12$ at each of $(1,0)$ and $(2,0)$. All other weights are $0$, including the weights at the five points outside $B$. Then in every context the line through the origin has probability $0$ and each of the two lines parallel to it has probability $\frac12$, as the strange state requires. So $\ket S$ lives on a torus with four crosscaps, and Theorem~\ref{thm:surface} shows that fewer crosscaps do not suffice.

\begin{theorem}[The surface of a one-qudit state]\label{thm:surface}
Let $\rho$ and $\sigma$ be states of one qudit of odd prime dimension $d$.
\begin{enumerate}[label=(\alph*)]
\item $b(\rho)=0$ if and only if $W_\rho\ge0$. So the surface of $\rho$ is the torus if $W_\rho\ge0$, and a non-orientable surface if $\rho$ is Wigner negative.
\item $b(\rho)\neq1$ and $b(\rho)\le2d-2$.
\item $b(U\rho U^\dagger)=b(\rho)$ for every Clifford unitary $U$.
\item If $W_\sigma\ge0$, then $b\big((1-\epsilon)\rho+\epsilon\sigma\big)\le b(\rho)$ for $0\le\epsilon\le1$. For every $k$, the set of states with $b\le k$ is closed.
\item The state $\omega_1=(\mathbf1-A(0))/(d-1)$, where $A(0)\colon\ket x\mapsto\ket{-x}$ is the parity operator, has $b(\omega_1)=2d-2$. So the bound in (b) is attained for every $d$. For $d=3$ the state $\omega_1$ is the strange state, which has $b=4$.
\end{enumerate}
\end{theorem}

\begin{proof}
(a) For empty $B$ the surface is the torus, and a function $w$ as in Definition~\ref{def:surface} is a probability distribution on phase space with the outcome distributions of all contexts as marginals. By Corollary~\ref{cor:unique} the only function with these marginals is $W_\rho$, so $w$ exists exactly when $W_\rho\ge0$.

(b) Suppose that $\rho$ lives on $T_B$ with $B=\{p\}$. For each context $\ell$ the weights of $w_\ell$ sum to $1$, so $w(p,\ell)=1-\sum_{r\neq p}w(r)$. This value does not depend on $\ell$. Hence $w$ is a function on the torus, and $\rho$ lives on $T$ itself. So $b(\rho)\neq1$.

For the upper bound, we construct a set $B$ that meets every line except one line $M$. The probability of $M$ must then sit at ordinary points, where every context sees the same weight. If we put the whole probability of $M$ at one point, then this probability must not exceed the probability of any other line through the point. For this reason we choose for $M$ a line of smallest probability. Let $m$ be the smallest probability among all outcomes of all contexts, and let $M$ be a line in $\Zd^2$ whose outcome has probability $m$. Let $B$ consist of all points of one line parallel to $M$ and of one point on each of the other $d-2$ lines parallel to $M$, so $|B|=2d-2$. Every line that is not parallel to $M$ meets the first of these lines, so $M$ is the only line that does not meet $B$.

Choose a point $r\in M$, put $w(r)=m$, and put $w=0$ at all other points outside $B$. Then the sum over $M$ is correct. Every other line through $r$ has probability at least $m$, by the choice of $m$. So on every line except $M$ a non-negative probability remains to be placed, and every such line meets $B$. For each of these lines we choose one point $p\in B$ on the line and let $w(p,\ell)$ be the remaining probability, where $\ell$ is the context of the line. All other values of $w$ are $0$. Then every line has the correct sum, so $\rho$ lives on $T_B$ and $b(\rho)\le2d-2$.

(c) A Clifford unitary acts on phase space by an affine symplectic map. The map permutes the phase points and the contexts and carries outcomes to outcomes with the same probability. So if $\rho$ lives on $T_B$, then $U\rho U^\dagger$ lives on $T_{B'}$, where $B'$ is the image of $B$.

(d) If $\rho$ lives on $T_B$ with weights $w$, then the mixture lives on $T_B$ with the corresponding mixture of $w$ and $W_\sigma$. For fixed $B$, the pairs $(\rho,w)$ that satisfy Definition~\ref{def:surface} form a compact set, since the conditions are closed and all weights lie between $0$ and $1$. The projection of this set to the states $\rho$ is therefore compact as well. The set of states with $b\le k$ is the union of these projections over the finitely many sets $B$ with at most $k$ points, so it is closed.

(e) The Wigner function of $\omega_1$ is $-(d-1)c$ at the origin and $c$ elsewhere, with $c=1/(d^2-d)$. A line through the origin contains the origin and $d-1$ other points, so it has probability $-(d-1)c+(d-1)c=0$. Every other line has probability $dc=1/(d-1)$.

Suppose that $\omega_1$ lives on $T_B$. Every phase point outside $B$ lies on a line through the origin, which has probability $0$, so $w$ vanishes outside $B$. The lines that do not contain the origin have positive probability, and hence each of them meets $B$. These lines are the sets $\{r:\sym{u}{r}=1\}$ with $u\neq0$.

To bound $|B|$ from below, we encode $B$ in a polynomial whose degree is at most $|B|$. Let $f(u)=\prod_{p\in B}(1-\sym{u}{p})$, a polynomial in the two coordinates of $u$ with coefficients in $\Zd$. Each factor has degree at most $1$, so $f$ has degree at most $|B|$. For $u\neq0$ the line $\{r:\sym{u}{r}=1\}$ contains a point $p\in B$, and the factor of $p$ vanishes, so $f(u)=0$. Moreover, $f(0)=1$. If we replace $u_i^d$ by $u_i$ until no exponent exceeds $d-1$, then the values of $f$ do not change, since $a^d=a$ for every $a\in\Zd$, and its degree does not grow. A polynomial with exponents at most $d-1$ is determined by its values on $\Zd^2$. The polynomial $(1-u_1^{d-1})(1-u_2^{d-1})$ has the same values as $f$, since $a^{d-1}=1$ for every $a\neq0$. So the reduced polynomial is $(1-u_1^{d-1})(1-u_2^{d-1})$, which has degree $2d-2$, and hence $|B|\ge2d-2$. This is the covering theorem of Jamison~\cite{Jamison} and of Brouwer and Schrijver~\cite{BrSch} in dimension two.

Conversely, let $B$ consist of the $2d-2$ non-zero multiples of two basis vectors $e_1$ and $e_2$. For $u\ne0$ at least one of $\sym{u}{e_1}$ and $\sym{u}{e_2}$ is not zero. If $\sym{u}{e_i}=a\neq0$, then the point $a^{-1}e_i$ of $B$ lies on the line $\{r:\sym{u}{r}=1\}$. Hence every line that misses the origin meets $B$. We put $w=0$ outside $B$. On each line that misses the origin we distribute the probability $1/(d-1)$ over its points in $B$, with the weights assigned to the context of this line, and we set the remaining values to $0$. So $\omega_1$ lives on $T_B$.
\end{proof}

The theorem says that crosscaps detect negativity, and that the surface of a Wigner-negative state has at least two crosscaps. Clifford unitaries preserve the number of crosscaps, and mixing with a classical state cannot increase the number.

The proof of (e) shows what a crosscap does. The strange state gives no weight to any point where the contexts agree, so all of its probability sits on the crosscaps.

For the Norrell state, half of the probability can stay at ordinary points. Its Wigner function is $\frac13$ at the origin, $-\frac16$ at $(1,0)$ and $(2,0)$, and $\frac16$ elsewhere. Take $B=\{(0,0),(0,1)\}$, and put weight $\frac16$ on each of the ordinary points $(0,2)$, $(1,2)$ and $(2,2)$. The remaining probability $\frac12$ sits at $(0,1)$ in the context $Z$ and at $(0,0)$ in the other three contexts. All other weights are $0$. Let us check the outcome probabilities. In the context $Z$ the row through the origin has probability $0$ and the two other rows have probability $\frac12$ each. A line of any other context meets the row of ordinary points $(0,2)$, $(1,2)$ and $(2,2)$ once, so it has probability $\frac16+\frac12=\frac23$ if it contains the origin and $\frac16$ otherwise. The sums of the Wigner function along the lines give the same values, so $b(N_+)\le2$, and $b(N_+)=2$ by parts (a) and (b).

\begin{table}[t]
\centering
\small
\begin{tabular}{@{}lc@{\qquad}lc@{}}
\toprule
Qutrit state & $b(\rho)$ & Ququint state & $b(\rho)$\\
\midrule
stabilizer & $0$ & $\ket{B,-1}$ & $5$\\
$\ket{N_+}$ & $2$ & $\ket{B,-e^{2\pi i/3}}$ & $5$\\
$\ket{H,1}$ & $3$ & $\ket{H,-1}$ & $5$\\
$\ket{XV_{\hat S}}$ & $3$ & $\ket{A,\omega^2}$ & $5$\\
$\ket S$ & $4$ & $\ket{A,-\omega^2}$ & $6$\\
 &  & $\ket{XV_{\hat S},1}$ & $6$\\
 &  & $\ket{H,i}$ & $8$\\
 &  & $\ket{B,e^{2\pi i/3}}$ & $8$\\
\bottomrule
\end{tabular}
\caption{The crosscap numbers of the non-degenerate Clifford eigenstates of~\cite{JP}, one from each Clifford orbit. The surface of $\rho$ is a torus with $b(\rho)$ crosscaps. A Clifford unitary and its eigenvalue label each ququint state. Here $\omega=e^{2\pi i/5}$, $H\ket k=5^{-1/2}\sum_j\omega^{-jk}\ket j$, $V_{\hat S}\ket k=\omega^{3k^2}\ket k$, $A=V_{\hat S}H^2$ and $B=HV_{\hat S}$, and the unitary of $\ket{XV_{\hat S},1}$ is $XV_{\hat S}$. The values for $\ket S$ and $\ket{N_+}$ are proved in the text. We found the others numerically.}
\label{tab:surface}
\end{table}

Table~\ref{tab:surface} lists the crosscap numbers of the Clifford eigenstates for the qutrit and for the ququint, the qudit with $d=5$. We compute $b(\rho)$ with a mixed-integer linear programme. The unknowns are a weight $s(r)\ge0$ for each phase point, a weight $e(r,\ell)\ge0$ for each phase point and context, and a number $z(r)\in\{0,1\}$ that says whether $r$ lies in $B$. The constraints are $e(r,\ell)\le z(r)$, and that the sum of $s(r)+e(r,\ell)$ over each outcome of $\ell$ is the probability of this outcome. The least value of $\sum_rz(r)$ is $b(\rho)$.

The crosscap number is not a function of mana. The strange state and the Norrell state have equal mana, and so do $\ket{A,\omega^2}$ and $\ket{A,-\omega^2}$, but in both pairs the surfaces differ. By part (d) of Theorem~\ref{thm:surface}, depolarising noise can only remove crosscaps, and it removes them in steps. For $(1-\epsilon)\proj S+\epsilon\,\mathbf1/3$ we find numerically that the crosscap number falls from $4$ to $3$ at $\epsilon=\frac37$, to $2$ at $\epsilon=\frac6{11}$ and to $0$ at $\epsilon=\frac34$. The value $1$ is skipped, as part (b) requires. By parts (b) and (e), no qutrit state has more crosscaps than the strange state.

Let us state the gluing in the language of Section~\ref{sec:cat}. The lattice $\Lambda_B$ is the set obtained from $d+1$ copies of $V$, one for each context, by identifying their points outside $B$. In categorical terms, $\Lambda_B$ is the pushout
\[
\begin{tikzcd}
\displaystyle\coprod_\ell\,(V\setminus B) \arrow[r,hook] \arrow[d] & \displaystyle\coprod_\ell V \arrow[d]\\
V\setminus B \arrow[r] & \Lambda_B
\end{tikzcd}
\]
where $\ell$ runs over the $d+1$ contexts and the map on the left identifies the copies. The choice $B=\emptyset$ gives back $V$. The weights are a family of distributions, one on each copy, that agree where the copies are identified.

How does the surface compare with the complex $K_\rho$ of Section~\ref{sec:space}? The surface records how much of phase space the sheets can share, whereas the complex $K_\rho$ records which contexts can share the whole of phase space. Neither invariant determines the other. The states $\ket{H,1}$ and $\ket{XV_{\hat S}}$ have equally many crosscaps, but different complexes. Conversely, the states $(1-\epsilon)\proj S+\epsilon\,\mathbf1/3$ with $\epsilon<\frac34$ all have the same complex, the hollow tetrahedron, but their crosscap numbers are $4$, $3$ and $2$. Moreover, some Wigner-negative states have a complex that can be contracted to a point (grade $3$ in Proposition~\ref{prop:sixspaces}), whereas by part (a) of Theorem~\ref{thm:surface} the surface detects every Wigner-negative state of one qudit.

Two earlier constructions are related. In the simplicial approach to contextuality~\cite{OKI}, two standard examples of contextuality are drawn on surfaces. The Mermin square, an arrangement of nine observables of two qubits, is drawn on a torus, and the CHSH scenario, in which each of two parties chooses between two observables, on a punctured torus. There the surface represents the measurements and is the same for all states, whereas here the surface depends on the state. Topological proofs of contextuality~\cite{ORBR} and bundle scenarios~\cite{BKO} also attach a space to the measurements. The contextuality degree of a set of Pauli observables~\cite{BHGMS} is the least number of contexts that a noncontextual assignment of values has to violate. This number belongs to the observables and does not refer to a state, and it counts contexts, whereas $b(\rho)$ counts phase points.

\begin{remark}\label{rem:surface}
A non-orientable surface is not a Riemann surface, but it has a double cover that is orientable. For a torus with $b\ge1$ crosscaps the cover has Euler characteristic $-2b$, twice that of the surface, so it is a closed orientable surface of genus $b+1$. The genus is $3$ for the Norrell state and $5$ for the strange state. The construction of a surface is special to one qudit. For $n$ qudits one can still ask for the least number of phase points at which the distributions of different maximal contexts have to disagree, and this number is again zero exactly when $W_\rho\ge0$. But phase space then has dimension $2n$ and a maximal context has dimension $n$, so the result is not a surface.
\end{remark}

% =====================================================================
\section{Constraints on stabilizer protocols}\label{sec:ops}

What can a stabilizer protocol do to the space of a state? The profile constrains stabilizer operations in a way that mana alone does not. Recall that the value $\nu_\rho(K)$ of the profile is $1$ if the state is classical on the subspace $K$, and larger than $1$ otherwise. Appendix~\ref{app:split} defines stabilizer protocols and their runs and contains the proofs.

Which Pauli operators of the input determine a given Pauli operator of the output? If we discard the second of two qudits, for example, then the expectation value of $T_u$ in the output is the expectation value of $T_u\otimes\mathbf1$ in the input. For each elementary stabilizer operation the answer is a linear relation $R$ between the two phase spaces, which we list in~\eqref{eq:relations}. Let $R(K)$ be the set of input operators related to a subspace $K$ of the output phase space. Then the profile of the output on $K$ is at most the profile of the input on $R(K)$ (Theorem~\ref{thm:run}(a)). So negativity on $K$ in the output comes from negativity on $R(K)$ in the input.

For a measurement of a context $I$ the bound holds on average over the outcomes, with $R(K)=(K\cap I\perpc)+I$. Here $I\perpc$ contains the operators that commute with $I$, the only operators that keep information about the input. In particular, the average norm after measuring $I$ is exactly $\nu_\rho(I\perpc)$.

A bound on an average does not limit a single outcome directly, since one unlikely outcome could have a large norm. However, every value of a profile is at least $1$. If one outcome has probability $p$ and value $\nu$ on $K$, then the other outcomes contribute at least $1-p$ to the average, and hence $p\,\nu+(1-p)\le\nu_\rho(R(K))$. This argument extends to a run $b$ of a protocol, that is, to one record of all outcomes and random choices. Let $R_b$ be the composite of the relations of its steps. If the run has probability $p_b$ and output $\sigma_b$, then $p_b(\nu_{\sigma_b}(K)-1)\le\nu_\rho(R_b(K))-1$, even if later steps depend on earlier outcomes and some outcomes are rejected. So amplification has a limited probability. If the input is classical on $R_b(K)$, then the output is classical on $K$, however unlikely the run is.

We now count the independent places of negativity. We define the \emph{negativity multiplicity} of a state as the largest number of pairwise orthogonal subspaces on which the state is not classical. Since the relations also preserve orthogonality, the multiplicity cannot grow along any run. A state of $m$ qudits has multiplicity at most $m$. Indeed, a subspace that is not a context contains a symplectic plane, and $\Zd^{2m}$ has room for at most $m$ pairwise orthogonal symplectic planes. A state of two qudits whose reduced states are both Wigner negative has multiplicity $2$, because the phase spaces of the two qudits are orthogonal. Therefore we obtain the following theorem, which is the case $m=1$ of Theorem~\ref{thm:run}(c).

\begin{theorem}[The negativity of one qudit cannot be split]\label{thm:nosplit}
No single run of a stabilizer protocol turns one qudit, in any state, into two qudits whose reduced states are both Wigner negative.
\end{theorem}

The theorem concerns each run separately, and the statement fails for the average output over the runs. For example, take a qutrit in the strange state, adjoin a second qutrit in the state $\ket1$, and toss a fair coin to decide whether to exchange the two qutrits. In each run one qutrit is in the strange state and the other is in a stabilizer state. If we forget the result of the coin toss, then the output is the average $\frac12(\proj S\otimes\proj1+\proj1\otimes\proj S)$ of the two runs. Both reduced states are now $\frac12(\proj S+\proj1)$, whose Wigner function is $-\frac16$ at the origin. So both qutrits are Wigner negative on average, although in every run only one qutrit is. For the same reason we count a mixed stabilizer ancilla as a random choice among pure ancillas, and the choice is part of the run. If we forget the choice, the statement fails (Appendix~\ref{app:split}).

Mana does not see this obstruction. Recall that mana is the logarithm of the norm $N(\rho)=\norm{W_\rho}_1$, which is multiplicative on product states and does not increase on average under stabilizer operations~\cite{Veitch}. This is the case of Theorem~\ref{thm:run}(a) in which $K$ is the whole output phase space. So mana excludes a conversion with certainty when the target has a larger norm than the input. Consider the strange state mixed with noise, $\sigma_\epsilon=(1-\epsilon)\proj S+\epsilon\,\mathbf1/3$, which is Wigner negative for $\epsilon<\frac34$. Its norm is $N(\sigma_\epsilon)=\frac53-\frac89\epsilon$ in this range. For $\frac{15-3\sqrt{15}}8\le\epsilon<\frac34$ this gives $N(\sigma_\epsilon)^2\le N(\proj S)$, so mana does not exclude the conversion of $\ket S$ into $\sigma_\epsilon\otimes\sigma_\epsilon$, but no single run achieves the conversion. The restriction to single runs is again essential, since for some $\epsilon<\frac34$ the average output over runs can equal $\sigma_\epsilon\otimes\sigma_\epsilon$. We will prove this in a forthcoming paper, where we also compare the multiplicity with the stabilizer nullity~\cite{BCHK}, a measure that decreases with the number of Pauli operators that stabilise a pure state.

% =====================================================================
\section{Discussion}\label{sec:discussion}

We have associated a space with every state of qudits of odd prime dimension. For a state with a non-negative Wigner function the space is the discrete torus, whereas for a Wigner-negative state the space has several sheets, one for each maximal set of contexts that a single probability distribution explains. For one qudit a second construction identifies points of the sheets and gives a surface, a torus with crosscaps. The construction starts from one site, the subspaces of phase space covered by their contexts. On this site the profile and the classical sieve show on which subspaces a state is Wigner negative, and the profile constrains stabilizer protocols.

Is negativity a cohomological obstruction? With real coefficients, gluing meets no obstruction. A signed gluing exists for every state, so only positivity can fail, and mana measures the failure as a distance to a simplex. However, integer coefficients can see more. Abramsky and coauthors~\cite{AMB,ABKLM} keep only the information about which outcomes are possible, that is, have non-zero probability. They ask whether a possible outcome of one context extends to a compatible family that assigns to every context an integer combination of its possible outcomes. The obstruction is a \v{C}ech cohomology class, and the state is contextual when the class is non-zero.

For $\ket S\otimes\ket S$ the class is non-zero for every possible outcome. A family that extends a possible outcome has total weight $1$ on every context, and we show that no compatible integer family with this property exists. Suppose that such a family exists, and let $x_\ell$ be its weight on the outcome $0$ of the line $\ell$. We first use the product contexts $\langle a\rangle\oplus\langle b\rangle$ with $a,b\neq0$. Here each strange state gives a non-zero outcome. The outcomes of $(a,b)$ and $(a,-b)$ are the sum and the difference of these two outcomes, and for two non-zero numbers modulo $3$ exactly one of the sum and the difference is $0$. So exactly one of the lines spanned by $(a,b)$ and $(a,-b)$ has outcome $0$, and $x_{\langle(a,b)\rangle}+x_{\langle(a,-b)\rangle}=1$.

Next, we use contexts that correlate the two qutrits. Let $g$ be a $2\times2$ matrix over $\Z_3$ with $\det g=-1$. Then $L_g=\{(a,ga)\}$ is a context, because the symplectic forms of the two qutrits cancel. An outcome of $L_g$ is a linear functional on this plane. The outcome $0$ vanishes on all four lines of $L_g$, and every other outcome vanishes on exactly one line. If $y_g$ denotes the weight of the outcome $0$ of $L_g$, then the other outcomes have total weight $1-y_g$, and $\sum_{\ell\subset L_g}x_\ell=4y_g+(1-y_g)=1+3y_g$. We add this equation for $g$ and $-g$. The lines on the left form four pairs spanned by $(a,ga)$ and $(a,-ga)$, and each pair has weight $1$ by the first step. So $4=2+3(y_g+y_{-g})$, which has no integer solution.

However, the class does not detect all negativity, since for one qudit the contexts meet only in $0$ and the class vanishes. Cohomology also explains why certain Clifford-covariant Wigner functions do not exist in even dimension~\cite{ROZF}.

How should we interpret the construction? In the cover of Section~\ref{sec:cover}, which has one sheet for each maximal context, every state gives a probability distribution on each sheet, that is, a distribution over phase points relative to a context. A distribution over phase points that does not depend on the context exists only for the classical states. The profile records, subspace by subspace, how far a state is from such a description.

The construction rests on two assumptions. First, $d$ is an odd prime. For two or more qubits no value assignment on all Pauli operators exists, because the products of the nine observables in the Mermin square contradict every assignment of fixed values. So no phase space has points that give the outcomes of all contexts, and the diagram~\eqref{eq:comparison} has no counterpart in this form. We have not treated odd dimensions that are not prime. Second, the only measurements are Pauli measurements, a choice that is adapted to stabilizer protocols.

\paragraph{Open questions.} Which covering sieves occur as the classical sieves of pure quantum states, and does the resulting stratification of the set $Q(V)$ of quantum states have a simple description? Does the negativity multiplicity equal the stabilizer nullity on pure states of two qudits? By Theorem~\ref{thm:surface} the crosscap number is $0$ or lies between $2$ and $2d-2$. For $d=3$ and $d=5$ we find numerically that all these values occur, for example for mixtures of the state $\omega_1$ of Theorem~\ref{thm:surface}(e) with $\mathbf1/d$. Do they occur for every $d$, and does the crosscap number have an operational meaning? What replaces the surface for more than one qudit? It would be interesting to know whether the values of the profile, the norms of the projections, determine the optimal rates of stabilizer protocols. We view the present work as a first step towards a geometry of quantum states in which negativity has a location as well as an amount.

\appendix
\section{Three proofs}\label{app:proofs}

This appendix proves three facts that the main text uses. Two of the proofs use one property of the Fourier transform. If we average a function on $V$ over the translations by a subspace $U$, then its transform is unchanged on $U\perpc$ and becomes $0$ outside $U\perpc$.

First, we prove~\eqref{eq:sheets}. By Lemma~\ref{lem:context}, $\mu_L$ is the average of $W_\rho$ over translations by $L$. Since $L\perpc=L$, its Fourier transform is $\chi_\rho$ on $L$ and $0$ outside $L$. There are $|\Lambda|=(d^n+1)c_n$ Lagrangian subspaces. Every non-zero $u\in V$ lies in exactly $c_n$ Lagrangian subspaces, and $u=0$ lies in every Lagrangian subspace. So the transform of $c_n^{-1}\sum_L\mu_L$ is $\chi_\rho(u)$ for $u\ne0$ and $d^n+1$ at $u=0$. The constant function $d^{-n}$ has transform $d^n$ at $u=0$ and $0$ elsewhere. Subtracting it gives a function with transform $\chi_\rho$, which is $W_\rho$.

Next, we compute the least norm of a signed model of the lines in a subspace. Let $K$ be a subspace and let $w$ be a signed model of the statistics of all lines in $K$. This means that the transform $\hat w(u)=\sum_r\omega^{\sym{u}{r}}w(r)$ equals $\chi_\rho(u)$ for every $u\in K$. The marginal of $w$ on $V/K\perpc$ is then the $K$-transform of $\chi_\rho$, whose $L^1$ norm is $\nu_\rho(K)$. By the triangle inequality a marginal cannot have a larger $L^1$ norm than the original function, so $\norm{w}_1\ge\nu_\rho(K)$. Conversely, we can spread each value of the $K$-transform evenly over the corresponding coset of $K\perpc$, which gives a model with $\norm{w}_1=\nu_\rho(K)$. Hence the lines in $K$ enter $K_\rho(t)$ exactly at $t=\nu_\rho(K)$.

Finally, we find cone points, that is, lines that we can add to every face. As in Section~\ref{sec:space}, no hollow simplex contains a cone point. Let $Y$ be the linear span of the support of $\chi_\rho$, and let $\ell$ be a line that is not contained in $Y$. We show that $\ell$ is a cone point of every $K_\rho(t)$. Let $w$ be a signed model for a set $A$ of lines with $\norm{w}_1\le t$, and let $w'$ be the average of $w$ over translations by $Y\perpc$. Then $\norm{w'}_1\le t$, and the transform of $w'$ is $\hat w$ on $Y$ and $0$ outside $Y$. On the lines of $A$ the transform still equals $\chi_\rho$, because $\chi_\rho$ vanishes outside $Y$. The line $\ell$ meets $Y$ only in the origin, so on $\ell$ the transform is $1$ at the origin and $0$ elsewhere, which is also the restriction of $\chi_\rho$ to $\ell$. So $w'$ is a model for $A\cup\{\ell\}$.

\section{Stabilizer operations cannot split the negativity of one qudit}\label{app:split}

A \emph{stabilizer protocol} is a sequence of Clifford unitaries, adjoined pure stabilizer states, Pauli measurements and partial traces. Each step may depend on earlier outcomes and on random choices, and outcomes may be rejected. A \emph{run} $b$ is one record of all outcomes and random choices, with probability $p_b>0$ and output $\sigma_b$. To prepare a mixed stabilizer ancilla, we choose a pure ancilla at random and record the choice.

To each elementary operation, with output phase space $V'$ and input phase space $V$, we assign a relation $R\subseteq V'\oplus V$. A pair $(u',u)$ belongs to $R$ if the expectation value of $T_u$ in the input contributes to the expectation value of $T_{u'}$ in the output:
\begin{equation}\label{eq:relations}
\begin{aligned}
\text{Clifford unitary, }r\mapsto gr+a:&\quad \{(gu,u):u\in V\},\\
\text{partial trace over }B:&\quad \{(u,u\oplus0):u\in V_A\},\\
\text{pure stabilizer ancilla }s:&\quad \{(u\oplus v,u):u\in V_A,\ v\in L_s\},\\
\text{Pauli measurement of }I:&\quad \{(u,u+c):u\in I\perpc,\ c\in I\}.
\end{aligned}
\end{equation}
Here $g$ is a symplectic matrix and $a$ a translation of phase space, and $V_A$ is the phase space of the system that remains or of the system to which we adjoin the ancilla. The subspace $L_s$ is the Lagrangian subspace on which $\chi_s$ is supported, and $\chi_s$ is a character on $L_s$. So an operator $T_u\otimes T_v$ with $v\notin L_s$ has expectation value $0$ and does not occur in the relation. The measurement keeps only the operators that commute with $I$. Since the outcome fixes the values of the operators in $I$, all operators $T_{u+c}$ with $c\in I$ contribute to the same output operator.

For $K\subseteq V'$ let $R(K)$ be the set of $u\in V$ with $(u',u)\in R$ for some $u'\in K$. For the measurement, $R(K)=(K\cap I\perpc)+I$. For example, adjoin a stabilizer ancilla to one qudit, and let $V_1$ and $V_2$ be the phase spaces of the two output qudits. Then $R(V_1)=V$ and $R(V_2)=0$, since the second output qudit carries no information about the input.

The relations respect commutation. If $(u_1',u_1),(u_2',u_2)\in R$, then
\begin{equation}\label{eq:isorel}
\sym{u_1}{u_2}=\sym{u_1'}{u_2'}.
\end{equation}
This identity is immediate in the first two cases. For the ancilla it holds because $\sym{v_1}{v_2}=0$ on $L_s$, and for the measurement because $\sym{u_1+c_1}{u_2+c_2}=\sym{u_1}{u_2}$ for $u_i\in I\perpc$ and $c_i\in I$. So $R$ sends orthogonal subspaces to orthogonal subspaces. The relation $R_b$ of a run is the composite of the relations of its steps, and it has the same property. In the example above, a later Clifford unitary can change $R_b(V_1)$ and $R_b(V_2)$, but the two remain orthogonal subspaces of the plane $V$. Two orthogonal subspaces of a plane cannot both be the plane, so at least one of them is a context. Part (c) of the following theorem generalises this argument.

\begin{theorem}\label{thm:run}
\begin{enumerate}[label=(\alph*)]
\item For a Clifford unitary, a partial trace or a pure stabilizer ancilla with input $\rho$ and output $\rho'$, $\nu_{\rho'}(K)\le\nu_\rho(R(K))$ for every $K\subseteq V'$. For a measurement of $I$ with outcome probabilities $p_\lambda$ and post-measurement states $\rho_\lambda$, $\sum_\lambda p_\lambda\,\nu_{\rho_\lambda}(K)\le\nu_\rho(R(K))$, with equality if $I\subseteq K$. The sum runs over the outcomes with $p_\lambda>0$.
\item For every run and every subspace $K$ of the output phase space, $p_b\,(\nu_{\sigma_b}(K)-1)\le\nu_\rho(R_b(K))-1$.
\item If the input is a state of $m$ qudits, then among any $m+1$ qudits of $\sigma_b$ at least one has a reduced state with non-negative Wigner function.
\end{enumerate}
\end{theorem}

\begin{proof}
(a) For a real function $q$ on phase space write $\hat q(u)=\sum_r\omega^{\sym{u}{r}}q(r)$. By Appendix~\ref{app:proofs}, $\nu_\rho(K)$ is the least $\norm{q}_1$ among the $q$ with $\hat q=\chi_\rho$ on $K$. Choose $q$ with $\hat q=\chi_\rho$ on $R(K)$ and $\norm q_1=\nu_\rho(R(K))$. In each case we construct from $q$ a function $q'$ whose transform is the characteristic function of the output on $K$. Then $\nu_{\rho'}(K)\le\norm{q'}_1$, and it remains to show that $q'$ has no larger norm than $q$.

\emph{Clifford unitary.} We have $\chi_{\rho'}(u)=\omega^{\sym{u}{a}}\chi_\rho(g^{-1}u)$. Take $q'(gr+a)=q(r)$, so that $\hat q'(u)=\omega^{\sym{u}{a}}\hat q(g^{-1}u)$.

\emph{Partial trace.} We have $\chi_{\rho'}(u)=\chi_\rho(u\oplus0)$. Take for $q'$ the marginal of $q$ on $V_A$.

\emph{Ancilla.} We have $\chi_{\rho'}(u\oplus v)=\chi_\rho(u)\chi_s(v)$. Take $q'=q\otimes W_s$, where $W_s\ge0$ has sum $1$. Then $\hat q'(u\oplus v)=\hat q(u)\chi_s(v)$. For $u\oplus v\in K$ this equals $\chi_{\rho'}(u\oplus v)$. Indeed, if $v\in L_s$, then $u\in R(K)$, and if $v\notin L_s$, then both sides are $0$.

A Clifford unitary permutes the values of $q$, a marginal cannot increase the norm, and the factor $W_s$ has norm $1$. So $\norm{q'}_1\le\norm q_1$ in these three cases, which proves the claim.

\emph{Measurement.} Let $\Pi=\Pi(I,\lambda)$, the projector onto the outcome $\lambda$. If $u\notin I\perpc$, then $T_u$ maps the range of $\Pi$ into the range of the projector of a different outcome, so $\Pi T_u\Pi=0$. If $u\in I\perpc$, then $T_u$ commutes with $\Pi$. We insert $\Pi=|I|^{-1}\sum_{c\in I}\omega^{-\lambda(c)}T_c$ into $p_\lambda\chi_{\rho_\lambda}(u)=\Tr(\Pi\rho\Pi\,T_u)$ and obtain
\begin{equation}\label{eq:chiupdate}
p_\lambda\,\chi_{\rho_\lambda}(u)=\frac1{|I|}\sum_{c\in I}\omega^{-\lambda(c)}\chi_\rho(u+c)\quad(u\in I\perpc),\qquad \chi_{\rho_\lambda}(u)=0\quad(u\notin I\perpc).
\end{equation}
For the signed distribution $q$ we keep the points that agree with the outcome and then spread their weight along $I$. Let $q_\lambda$ be the restriction of $q$ to the points $r$ with $\res{\sym{\cdot}{r}}{I}=\lambda$, extended by $0$, and let $q'_\lambda$ be the average of $q_\lambda$ over translations by $I$. Then $\hat q'_\lambda(u)=0$ for $u\notin I\perpc$, and for $u\in I\perpc$
\begin{equation*}
\hat q'_\lambda(u)=\hat q_\lambda(u)=\frac1{|I|}\sum_{c\in I}\omega^{-\lambda(c)}\hat q(u+c).
\end{equation*}
If $u\in K\cap I\perpc$, then all $u+c$ lie in $R(K)$, so $\hat q'_\lambda=p_\lambda\chi_{\rho_\lambda}$ on $K$. Therefore $p_\lambda\nu_{\rho_\lambda}(K)\le\norm{q'_\lambda}_1\le\norm{q_\lambda}_1$ if $p_\lambda>0$. The $q_\lambda$ have disjoint supports and sum to $q$, so $\sum_\lambda\norm{q_\lambda}_1=\norm q_1=\nu_\rho(R(K))$, and summing over $\lambda$ gives the claim.

For equality let $I\subseteq K$ and put $K_0=K\cap I\perpc=R(K)$. By~\eqref{eq:chiupdate}, the $K_0$-transform of $p_\lambda\chi_{\rho_\lambda}$ is the $K_0$-transform of $\chi_\rho$ restricted to the functionals that agree with $\lambda$ on $I$. Different outcomes $\lambda$ correspond to disjoint sets of functionals, so the norms add up. So $\sum_\lambda p_\lambda\nu_{\rho_\lambda}(K_0)=\nu_\rho(K_0)$, and $\nu_{\rho_\lambda}(K)\ge\nu_{\rho_\lambda}(K_0)$ by Proposition~\ref{prop:profile}(c). Hence the average of $\nu_{\rho_\lambda}(K)$ is also at least $\nu_\rho(K_0)=\nu_\rho(R(K))$.

(b) Every $\nu$ is at least $1$. So for one outcome $\lambda$ of a measurement, $p_\lambda(\nu_{\rho_\lambda}(K)-1)\le\sum_\mu p_\mu(\nu_{\rho_\mu}(K)-1)\le\nu_\rho(R(K))-1$. For the other operations the bound is (a), and a random choice only multiplies the left side by a probability. If the bound holds for a first step with $(p_1,R_1)$ and for a second step with $(p_2,R_2)$, then applying it to $K$ and to $R_2(K)$ gives it for both steps together, with probability $p_1p_2$ and image $R_1(R_2(K))$.

(c) Let $V_1,\dots,V_{m+1}$ be the phase spaces of the $m+1$ output qudits. They are pairwise orthogonal, and so are the subspaces $R_b(V_i)$ of $V=\Zd^{2m}$. If none of the $R_b(V_i)$ were isotropic, each would contain a symplectic plane $H_i$. Pairwise orthogonal symplectic planes are linearly independent, so $\dim V\ge2(m+1)$, a contradiction. So some $R_b(V_i)$ is a context, and $\nu_\rho(R_b(V_i))=1$. By (b), $\nu_{\sigma_b}(V_i)=1$, that is, the reduced state on the $i$-th qudit has a non-negative Wigner function.
\end{proof}

The same argument bounds the negativity multiplicity of Section~\ref{sec:ops}. Let $K_1,\dots,K_k$ be pairwise orthogonal subspaces with $\nu_{\sigma_b}(K_i)>1$. Then the $R_b(K_i)$ are pairwise orthogonal, and $\nu_\rho(R_b(K_i))>1$ by (b). So the multiplicity of $\sigma_b$ is at most the multiplicity of $\rho$.

For $m=1$ part (c) says that the negativity of one qudit cannot be split. The statement needs the record of the random choices. In the following example, unlike the one in Section~\ref{sec:ops}, the only random choice is the preparation of the ancilla. Let $\sigma=\frac12(\proj{00}+\proj{{+}{+}})$, a mixture of two stabilizer states of two qutrits, where $\ket+=\frac1{\sqrt3}(\ket0+\ket1+\ket2)$. Write $p_i$ and $q_i$ also for the unit vectors along the coordinates $(p_1,p_2,p_3,q_1,q_2,q_3)$ of $\Z_3^6$. On the state $\ket S\otimes\sigma$ the orthogonal symplectic planes spanned by $\{p_1+p_3,\ q_1+p_2\}$ and by $\{p_1+q_2,\ q_1+2q_3\}$ both have $\nu=\frac{11}9$.

To see this, note that the operators of the form $Z^aZ^b$ have the value $1$ on $\ket{00}$, and the operators $X^aX^b$ have the value $1$ on $\ket{{+}{+}}$. If the ancilla is $\ket{00}$, then the first plane carries the strange state. The second plane carries the maximally mixed state, since each of its non-zero vectors contains an $X$ operator on the ancilla. If the ancilla is $\ket{{+}{+}}$, then the two planes exchange their roles. On average each plane carries $\sigma_{1/2}=\frac12\proj S+\frac12\,\mathbf1/3$, and $N(\sigma_{1/2})=\frac53-\frac49=\frac{11}9$.

So after a Clifford unitary, which maps the two planes to the phase spaces of two qutrits, these qutrits have Wigner-negative reduced states if we forget which of the two ancillas was prepared. The average of the two ancillas is a state of two qutrits with a non-negative Wigner function. In the model of~\cite{Dec}, where such states are free and carry no record of a preparation, the negativity of one qutrit can therefore be split. Hence the theorem depends on the restriction to stabilizer ancillas with a recorded preparation.

\section{The space of a state as an open subspace of phase space}\label{sec:categorical}

Section~\ref{sec:concrete} describes the space of a state by glued sheets. This appendix gives a second, categorical description, in Grothendieck's sense that a space is described by its category of sheaves, and compares the two descriptions. The main text does not depend on this appendix. A \emph{topos} is a category with the formal properties of the category of sheaves on a space, and the presheaves on any small category form a topos. Two objects carry the categorical picture, one for all states at once and one for each state.

In the topos of presheaves on $\Iso(V)$, the outcome presheaf $D(I)=\Hom(I,\Zd)\cong V/I\perpc$ is a generalised space. Its category of elements $\int D$ has as objects the pairs of a context and an outcome of this context. The projection $\int D\to\Iso(V)$ has one fibre $V/I\perpc$ over each context, and the coarse-graining maps relate the fibres. A \emph{global point} of $D$ is a choice of one outcome for each context that is compatible with these maps. A probability measure on this object, in the sense of a compatible family of probability measures on the fibres, is a point of $E(V)$. So every quantum state is a probability measure on $\int D$. Let $n\ge2$. Then the global points of $D$ are the phase points, by~\eqref{eq:Vlimit}, and a state is classical exactly when its measure is a mixture of global points. For $n=1$ every point of $E(V)$ is a mixture of global points, and one first adjoins a stabilizer ancilla, as in Remark~\ref{rem:single}.

The presheaf $D$ is the stabilizer counterpart of the spectral presheaf in the topos approach of Isham and Butterfield~\cite{IB}, on which quantum states become measures~\cite{Doring}. The Bohr topos of Heunen, Landsman and Spitters~\cite{HLS} is a related construction with covariant functors. Nakayama~\cite{Nakayama} uses Grothendieck topologies on a category of contexts that consists of commutative algebras of observables. Our site also contains the non-isotropic subspaces, which are not contexts and which the contexts cover. The Kochen--Specker theorem says that, for a Hilbert space of dimension at least $3$, the spectral presheaf has no global points~\cite{IB}. In contrast, for $n\ge2$ the presheaf $D$ has $d^{2n}$ global points, the phase points. A Wigner-negative state is a measure on $D$ that is not a mixture of these points.

Next, we describe the space of one state. Let $\Lambda_1$ be the set of lines of $V$ and let $\mathcal L$ be the poset of non-empty sets of lines, ordered by inclusion. As in Proposition~\ref{prop:site}, the sieves on $A\in\mathcal L$ that contain every non-empty subset of $A$ lying in a context form a Grothendieck topology $J'$ on $\mathcal L$. Phase space, seen through all its contexts, is the representable presheaf $y(\Lambda_1)$. In general $y(A)$ has one element over each non-empty subset of $A$ and no element over any other set of lines. A subobject of $y(\Lambda_1)$ is therefore given by the sets over which it has an element, and these sets are closed under passing to non-empty subsets. So the subobjects are the sieves on $\Lambda_1$, that is, the simplicial complexes on $\Lambda_1$. A state $\rho$ determines the complex $K_\rho$, and we write the corresponding subobject as a union over the facets of $K_\rho$,
\begin{equation}\label{eq:Xrho}
\mathcal X_\rho=\bigcup_{\varphi\text{ facet of }K_\rho}y(\varphi)\ \subseteq\ y(\Lambda_1).
\end{equation}
We write $\mathcal X_\rho$ to distinguish this presheaf from the glued sheets $X_\rho$ of Section~\ref{sec:concrete}. For the strange state $\Lambda_1$ consists of four lines and the facets are the four triples. So $\mathcal X_\rho$ has one element over each of the $14$ non-empty proper subsets of $\Lambda_1$ and no element over $\Lambda_1$ itself.

A union of representables is a colimit, glued along the intersections. So~\eqref{eq:Xrho} carries out the gluing of Section~\ref{sec:concrete} in the topos, with one representable sheet $y(\varphi)$ for each facet. For two facets that share a line, for example, the square
\[
\begin{tikzcd}
y(\varphi\cap\varphi') \arrow[r,hook] \arrow[d,hook] & y(\varphi) \arrow[d,hook]\\
y(\varphi') \arrow[r,hook] & y(\varphi)\cup y(\varphi')
\end{tikzcd}
\]
is both a pullback and a pushout. Since $y(\Lambda_1)$ is the terminal presheaf, the topos of phase space is the topos of presheaves on $\mathcal L$. The subobjects of the terminal object of a topos play the role of the open subsets of a space, so $\mathcal X_\rho$ defines an open subtopos of the topos of phase space.

\begin{proposition}\label{prop:opensub}
\begin{enumerate}[label=(\alph*)]
\item $\mathcal X_\rho=y(\Lambda_1)$ if and only if $\rho$ is classical. For a Wigner-negative state, $\mathcal X_\rho$ is a proper open subspace of phase space.
\item $\mathcal X_\rho$ is $J'$-dense in $y(\Lambda_1)$, so its sheafification is all of phase space. No single context sees the missing part.
\item $\mathcal X_\rho$ has a global point, a map from the terminal object $y(\Lambda_1)$, if and only if $\rho$ is classical. For every state it has local points over every set of lines lying in a context.
\item The homotopy type, or shape, of $\mathcal X_\rho$ is the geometric realisation $|K_\rho|$. Concretely, $\mathcal X_\rho$ is the finite topological space of non-empty faces of $K_\rho$ with the Alexandrov topology, which is weakly homotopy equivalent to $|K_\rho|$~\cite{McCord}.
\item Allowing signed models of norm at most $t$ gives an increasing family $\mathcal X_\rho(t)$ of open subspaces, equal to phase space from $t=N(\rho)$ on.
\end{enumerate}
\end{proposition}

\begin{proof}
(a) $\mathcal X_\rho=y(\Lambda_1)$ exactly when $\Lambda_1$ is a face, which is Theorem~\ref{thm:hollow}(b). (b) $K_\rho$ contains every set of lines lying in a context (Theorem~\ref{thm:hollow}(a)), so it is a covering sieve for $J'$, and a dense monomorphism becomes an isomorphism after sheafification~\cite{MM}. (c) A map $y(\Lambda_1)\to \mathcal X_\rho$ is an element of $\mathcal X_\rho(\Lambda_1)$, which is non-empty exactly when $\Lambda_1\in K_\rho$. (d) The slice of the presheaf topos over $\mathcal X_\rho$ is the presheaf topos on the poset of non-empty faces of $K_\rho$, whose shape is the nerve of that poset~\cite{Moerdijk}, the barycentric subdivision of $K_\rho$. (e) Theorem~\ref{thm:hollow}(d).
\end{proof}

Part (c) says that the dashed arrow in
\[
\begin{tikzcd}
& \mathcal X_\rho \arrow[d,hook]\\
y(\Lambda_1) \arrow[ur,dashed] \arrow[r,"\mathrm{id}"'] & y(\Lambda_1)
\end{tikzcd}
\]
exists exactly when $\rho$ is classical. So a Wigner-negative state is a classical state on phase space locally, at every context, but its space has no global point. The space is an open and dense part of phase space, where dense means that it contains every set of lines lying in a context.

Note that we exclude the empty set of lines from $\mathcal L$ on purpose. Otherwise every $\mathcal X_\rho$ would contain the bottom element, and its shape would be a cone, contractible for every state. For the same reason the subspace sieve $C_\rho$ of Section~\ref{sec:moduli}, which contains the subspace $0$, carries the stratification but not the shape.

How do the glued sheets $X_\rho$ and the presheaf $\mathcal X_\rho$ compare? The complex $K_\rho$ determines $\mathcal X_\rho$, and it determines the sheets of $X_\rho$ and their gluing, though not the distributions $\mu_\varphi$. Conversely, each of $X_\rho$ and $\mathcal X_\rho$ determines $K_\rho$. Indeed, the facets determine a simplicial complex, and a sieve on $\Lambda_1$ is a simplicial complex. So the two descriptions define the same equivalence relation on states, the same gradation of $Q(V)$ (Section~\ref{sec:gradationsub}) and the same homotopy type.

The descriptions differ in three ways. First, the glued sheets carry probability distributions $\mu_\varphi$, which are in general not unique. The presheaf forgets the distributions and records only over which families of contexts the measure on $\int D$ descends to phase space. Second, gluing sheets along a context identifies marginals and does not say which points to identify. In the presheaf topos the gluing becomes the colimit~\eqref{eq:Xrho}, which is the reason to use Grothendieck's notion. Third, only the categorical description expresses that the space of a Wigner-negative state is dense in phase space, with local points but no global point.

\section*{Acknowledgments}

K.L.R. expresses sincere gratitude to Prof.\ P.~S.~Satsangi and The Dayalbagh Science of Consciousness for foundational motivation, guidance, and insightful perspectives on perceiving the linguistic and structural aspects of abstract mathematics in quantum mechanics. This work was funded by the DST-WISE KIRAN Ph.D.\ fellowship under grant DST/WISE-PhD/PM/2023/32(G). We used Claude (Anthropic) to check proofs, run the computations and draft text; all statements were checked by the authors.

\end{document}